%% file: main_paper_c.tex
\documentclass[12pt,letterpaper]{article}

\usepackage[margin=1.25in]{geometry}
\usepackage{setspace}
\usepackage[T1]{fontenc}
\usepackage[utf8]{inputenc}
\usepackage{lmodern}
\usepackage{microtype}
\usepackage{amsmath,amsthm,amssymb,amsfonts,mathtools}
\usepackage[authoryear,round]{natbib}
\usepackage{graphicx}
\usepackage{array}
\usepackage{enumitem}
\usepackage{aliascnt}
\usepackage[title]{appendix}
\usepackage[colorlinks,linkcolor=blue,citecolor=blue,urlcolor=blue]{hyperref}

\numberwithin{equation}{section}

\theoremstyle{plain}
\newtheorem{theorem}{Theorem}[section]
\newaliascnt{lemma}{theorem}
\newtheorem{lemma}[lemma]{Lemma}
\aliascntresetthe{lemma}
\newaliascnt{proposition}{theorem}
\newtheorem{proposition}[proposition]{Proposition}
\aliascntresetthe{proposition}
\newaliascnt{corollary}{theorem}

\aliascntresetthe{corollary}
\theoremstyle{definition}
\newaliascnt{definition}{theorem}

\aliascntresetthe{definition}
\newaliascnt{remark}{theorem}

\aliascntresetthe{remark}

\newcommand{\R}{\mathbb{R}}

\title{Equilibrium with Differentiated Products as the Quantile Function of the Economy}
\author{Paul Navas\thanks{Department of Statistics, TU Dortmund University, Dortmund, Germany. Email: paul.navas@tu-dortmund.de. ORCID: 0009-0005-6885-2108. The author used Claude (Anthropic) to edit the text, to simplify some proofs, to generate the figures and to check the references, and reviewed and verified all of its output.}}

\begin{document}

\maketitle

\begin{abstract}
A continuum of consumers spends a budget on differentiated products in fixed supply. With homothetic preferences, the equilibrium allocation is a quantile function: the optimal-transport map, for a logarithmic cost, from the distribution of consumer characteristics (the reference) to the supply, with the price system as its potential. Homothetic preferences and Shephard's duality are the multiplicative counterparts of quasilinear utility and the Legendre transform, respectively. The reference is identified, not chosen: a consumer's choice depends only on her budget shares, which household surveys record. The quantile regions, centered at equal budget shares, consist of the products bought by the consumers with the least dispersed shares. Market clearing prescribes the Gauss curvature of a convex set, and existence, uniqueness and comparative statics of prices follow. The model is testable, and relative prices after counterfactual changes in population or supply are identified. Existence, uniqueness and identification extend to a continuum of goods.

\end{abstract}

\input{paper_c_sec_i}

\input{paper_c_sec_ii}

\input{paper_c_sec_iii}

\input{paper_c_sec_iv}

\input{paper_c_sec_v}

\input{paper_c_sec_vi}

\input{paper_c_sec_vii}

\input{paper_c_sec_viii}

\input{paper_c_app_a}

\bibliographystyle{plainnat}
\bibliography{paper_c}

\end{document}

%% file: paper_c_sec_i.tex
\section{Introduction}\label{sec:intro}

Consider a market in which a large population of consumers spends a budget on differentiated products, each consumer buying one unit of one product (the unit-demand assumption of hedonic and matching models) and each product available in a given quantity. An equilibrium of this market is a price system together with an allocation of products to consumers such that every consumer buys a product that is best for her at those prices, and the demand for each product equals its supply. With a continuum of consumers, the allocation is a function on the \emph{set of consumers} \citep[Section~2]{aumann1964}. The economy is described by the distribution of consumer characteristics \citep[Proposition, p.~161]{harthildenbrandkohlberg1974}. \citet[Theorem~1]{harthildenbrandkohlberg1974} show that two atomless economies with the same distribution of characteristics have (up to limit points) the same set of equilibrium distributions of consumption, and for this reason call the distribution ``a concise and accurate description of an economy'' (p.~159). For an exchange economy with differentiated, indivisible commodities, \citet[Section~2.7 and Theorem~1]{mascolell1975} proves the existence of Walrasian equilibrium. As in his economy, the supply of products is exogenous in this market. Consumers in this market spend a budget, whereas his consumers trade endowments.

\begin{table}[!ht]
\centering
\caption{Quasilinear market (Section~\ref{sec:intro}), homothetic market (Sections~\ref{sec:market} to~\ref{sec:clearing}).}\label{tab:markets}
\medskip
\begin{tabular}{@{}>{\raggedright\arraybackslash}p{0.25\textwidth}>{\raggedright\arraybackslash}p{0.34\textwidth}>{\raggedright\arraybackslash}p{0.34\textwidth}@{}}
\hline
 & Quasilinear market & Homothetic market \\
\hline
Wealth acts on bundles by & translation (adds money) & homothety (scales every quantity) \\
She buys the product with the highest & difference of utility and price & ratio of utility to price \\
Optimal-transport cost & bilinear & logarithmic, $\log \langle z, q \rangle$ \\
Consumer side & surplus $f(u) = \max_y ( \langle u, y \rangle - f^{\ast}(y) )$, convex & unit cost $F(z) = \min_q P(q) \langle z, q \rangle$, concave, homogeneous of degree 1 \\
Price side & price $f^{\ast}(y)$ & prices $P(q)$, and the set $K$ of price-scaled products \\
Duality, unique up to linear maps & Legendre transform $f \leftrightarrow f^{\ast}$ & Shephard's duality, copolarity $K^{\ast} \leftrightarrow K$, with $K^{\ast} = -\{ F \ge 1 \}$ \\
Market divergence & Bregman divergence of $f$ & L-divergence of $\log F$ \\
Equilibrium allocation & $T = \nabla f$ & $P(T(z))\, T(z) = \nabla F(z)$ (Shephard's lemma) \\
Market clearing, with densities & Monge-Amp\`ere equation for $f$ & prescribed Gauss curvature of the boundary of $K$ \\
\hline
\end{tabular}
\end{table}

The natural questions to address are existence and uniqueness of equilibrium prices, how they change when the population or the supply changes, and which restrictions an equilibrium imposes on the prices and purchases observed in such a market. This paper answers all three for a market in which consumers spend a budget, by showing that the equilibrium allocation is the quantile function of the supply relative to the population, with the price system as the potential of the optimal transport problem it solves. With a budget constraint and homothetic preferences, a consumer compares products by the \textbf{ratio} of utility to price, whereas with quasilinear utility she compares them by their difference. In logarithms, the ratio is again a difference, and the quantile function is an optimal-transport map for a logarithmic cost function (whereas the quasilinear case has a bilinear cost). Up to a shift of the origin, homothetic and quasilinear preferences are the only preferences that changes of wealth preserve, the first by multiplying bundles and the second by adding money (Section~\ref{sec:market}). The two markets correspond term by term (Table~\ref{tab:markets}), with Shephard's duality between unit costs and prices in the place of the Legendre transform; up to linear maps, the first is the only duality on pseudo-cones and the second the only one on convex functions (Section~\ref{sec:duality}). The first welfare theorem has the same two forms: every equilibrium allocation maximizes total utility in the quasilinear market and total logarithmic utility, the Nash social welfare, in the homothetic one (Section~\ref{sec:duality}). Market clearing states that the push-forward of the population by the allocation is the supply. With this logarithmic cost, the condition is a single equation for the price system, which prescribes the curvature of a convex set determined by the products and their prices, and existence, uniqueness and comparative statics of the prices are obtained from this equation (Sections~\ref{sec:duality} and~\ref{sec:clearing}). Under the same assumptions, a consumer is characterized by her budget shares, which do not depend on her wealth and which household budget surveys record, so that the distribution of consumer characteristics is \textit{identified}. Because the quantile function is defined relative to the population, its quantile regions (centered at the consumer with equal budget shares) have an economic meaning: they consist of the products bought by the consumers whose budget shares are least dispersed, and the fraction of the population that defines each region is identified as well (Section~\ref{sec:quantile}).\footnote{For a reference distribution that the analyst chooses for mathematical or statistical convenience, the center and the content of the regions are set by that choice and do not have such a meaning.} 

For a scalar outcome represented as $Y = Q(U)$, with $Q : (0,1) \to \R$ its quantile function and $U$ uniform on $(0,1)$, the variable $U$ is the \emph{rank} of the individual, which measures her position in the population as the fraction of individuals whose outcome is at most hers \citep[p.~248]{chernozhukovhansen2005}. Outcomes in $\R^d$ do not have a canonical order, and the counterpart of $Q$ is the quantile function of their distribution $\nu$ relative to a reference distribution $\mu$ with a density on $\R^d$, where $\mu$ replaces the uniform distribution on $(0,1)$ (\citealp[Definition~2.3]{chernozhukovgalichonhallinhenry2017}, where it is called a vector quantile; \citealp[Definition~2.2]{hallindelbarriocuestaalbertosmatran2021}). This quantile function is a map $T : \R^d \to \R^d$ such that (i) $T$ is the gradient of a convex function $f : \R^d \to \R$ almost everywhere with respect to $\mu$ and (ii) $T(U)$ has distribution $\nu$ when $U$ has distribution $\mu$. By convex duality, property (i) holds if and only if $T(u)$ maximizes $\langle u, y \rangle - f^{\ast}(y)$ over $y \in \R^d$, where $f^{\ast} : \R^d \to \R \cup \{+\infty\}$, the convex conjugate of $f$, is a \emph{potential} of $T$. Now let $\mu$ be the distribution of consumer characteristics and $\nu$ the distribution of the products supplied, and let a consumer $u$ have utility $\langle u, y \rangle$ from a product $y$ and pay the price $f^{\ast}(y)$. Then property (i) states that every consumer buys a product that is best for her at the prices, and property (ii) states that the demand for each product equals its supply. In a market, the distribution relative to which the quantile function is defined is thus given by the economy (and not set arbitrarily): \emph{the reference distribution is the distribution of consumer characteristics}, by which Hart, Hildenbrand and Kohlberg describe the economy. The quantile function of the supply relative to this distribution is the equilibrium allocation (the rank of a product is its buyer), and its potential is the price system.

With quasilinear utility $\langle u, y \rangle - f^{\ast}(y)$, the wealth of a consumer does not affect her choice. Under this assumption, which is appropriate for matching and for markets with transfers, equilibrium has been characterized as the solution of an optimal-transport problem whose dual potentials are the prices (\citealp[Theorem~4]{gretskyostroyzame1992}; \citealp[Theorem~10]{ekeland2010}; \citealp[Section~3]{chiapporimccannnesheim2010}; \citealp[Section~2.4]{galichon2016}). In these works, a consumer is a type, a point of an abstract space, and her valuation of each product is a given function of her type; the distribution of the types then has a meaning only together with that function, because relabeling the types changes the distribution and not the economy. In the market of this paper, a consumer is a measured vector and the model specifies her valuation as a function of it, so that the distribution of the consumers is itself an observable. For a consumer who spends a budget, wealth determines how much she buys, and with homothetic preferences (the assumption behind price indices and CES demand) it does not affect the shares of her budget that she spends on the $d$ goods of the economy. She is therefore characterized by her vector of budget shares $s$, a point of the open simplex $\Delta^{d-1} = \{ s \in \R^d : s_i > 0,\ s_1 + \dots + s_d = 1 \}$.

Homothetic preferences are quasilinear in the \textit{logarithm} of wealth: up to a monotone transformation, the utility of a quantity $e^{\ell}$ of a bundle with composition $q \in \Delta^{d-1}$ is $\ell + \log u(q)$, where $u(q)$ is the utility of a unit quantity of $q$, just as quasilinear utility is the sum of money and of the utility of the product. Wealth thus acts on bundles by multiplication, as it acts by addition under quasilinear utility (Section~\ref{sec:market}). A consumer with budget shares $s$ is equivalently described by her \emph{scarcity prices} $z \in \Delta^{d-1}$, $z_i = s_i^{-1} / \sum_j s_j^{-1}$, the prices at which a consumer with the symmetric Cobb-Douglas utility would buy the composition that she buys: they are inversely proportional to her budget shares, so that the goods that are scarce in what she buys are the expensive ones. At these prices, a unit quantity of composition $q$ is worth $\langle z, q \rangle$ \textit{to her}, and its logarithm, $c(z,q) = \log \langle z, q \rangle$, is the logarithmic cost. In terms of her budget shares, $c(z,q) = \log \sum_i q_i / s_i - \log \sum_j s_j^{-1}$, which for a composition $q$ that contains every good is the cost function of \citet[equations~(1.7) and~(2.1)]{palwong2018} up to terms that depend on only one of $q$ and $s$. The equilibrium uses homotheticity only insofar as a consumer's utility is proportional to the quantity of the product that she buys (Section~\ref{sec:market}).

A product with composition $q$ is offered at a price $P(q) > 0$. The model assumes that, through this product, a unit of utility costs her its price times the value of its composition at her scarcity prices, that is, $P(q) \langle z, q \rangle$. This is the central assumption, and recorded prices and purchases test it (Section~\ref{sec:quantile}). She then buys the product for which this cost is minimized, and in logarithms, with $\psi = -\log P$, she minimizes $c(z,q) - \psi(q)$. The two equilibrium conditions are thus properties (i) and (ii) with the cost function $c$ in the place of the bilinear one, so that the equilibrium allocation $T : \Delta^{d-1} \to \overline{\Delta}^{d-1}$ (with values in the closed simplex, because a product may lack some goods) is the quantile function of the supply $\nu$ relative to the population $\mu$ (the distribution of the scarcity prices), and $\psi$ is its potential. When every product consists of a single good, the market is the additive random utility model of discrete choice: with $\psi_k$ the value of $\psi$ at good $k$, consumer $z$ buys the good that maximizes $\psi_k -\log z_k$, market clearing is the inversion of market shares \citep[p.~249]{berry1994}, and the logit model \citep[Lemma~1]{mcfadden1974} is the case in which $\mu$ is the uniform distribution on $\Delta^{d-1}$. Since $\mu$ is identified from budget shares, the distribution of the shocks $\varepsilon_k = -\log z_k$, which a discrete choice model assumes (\citealp[p.~251]{berry1994}; \citealp[p.~850]{chernozhukovgalichonhenrypass2021}), is identified in this market. An unrecorded product quality is identified up to a constant by the same inversion, since the model fixes the coefficient of the log price, which Berry estimates with instruments (Section~\ref{sec:quantile}).

For general products, $\mu$ and $\nu$ identify the prices (up to the num\'eraire) and the allocation if the population has a density with a convex support, and more generally under the conditions of Proposition~\ref{prop:identification}, which also cover a continuum of goods. Uniqueness allows one to identify \textit{counterfactual} prices as well: a change in $\mu$ or in $\nu$ (a demographic shift, a new product, the withdrawal of one) defines a new pair of distributions, and when this pair satisfies the same conditions, its unique equilibrium prices are the prices of the market after the change. If the new pair had several equilibria, it would not determine which of them obtains after the change, and the counterfactual prices would not be identified. A quantile function relative to a \textit{chosen} reference exists for every distribution of the data and so does not have testable implications, whereas the equilibrium, whose prices $\mu$ and $\nu$ identify, is a restriction on the observed prices and purchases that \textit{can fail}. In econometric models, the reference is an artifact: the hedonic models of \citet[pp.~845 and~850]{chernozhukovgalichonhenrypass2021} normalize the distribution of the unobserved tastes (not identified in a single market) in order to identify preferences, and the demand for qualities is the quantile function of the observed qualities relative to this normalized distribution. With quasilinear utility, \citet[Section~4.2.3, p.~127]{ekelandgalichonhenry2012} view the baseline distribution of a multivariate risk measure as ``a distribution of consumers'', the conjugate potential as a price and the matching of the two distributions as the equality of demand and supply. Relative to the hedonic models, the market of this paper is the complementary case: the distribution of tastes, which is the reference, is identified from the shares of consumption outside the market under study (purchases inside this market record the supply) and is not a deliberate choice of the analyst; preferences are assumed homothetic; and the unknown is the price system.

The choice of the reference measure and of the cost function determines how outcomes are compared \citep[Section~1.2]{hallindelbarriocuestaalbertosmatran2021}. In the market, the center of the reference is the barycenter $z^{\ast} = (1/d, \dots, 1/d)$ of $\Delta^{d-1}$, the consumer with equal budget shares, for whom the cost $c(z^{\ast}, q) = -\log d$ is the same for every product, so that she chooses based only on the price. A consumer $z$ is at distance $\rho(z) = \log \left( \mathrm{AM}(z) / \mathrm{GM}(z) \right)$ from the center (Section~\ref{sec:duality}), with $\mathrm{AM}$ and $\mathrm{GM}$ the arithmetic and the geometric mean of her scarcity prices; in terms of budget shares, $\rho$ is the \textit{logarithm} of the ratio of their geometric to their harmonic mean, which is zero only at equal shares and large if one of the shares is small. With single-good products, $\rho(z)$ is the mean of her shocks $\varepsilon_k$ minus $\log d$. Relative to the spherical uniform distribution on the open unit ball $\mathbb{B}^d$, which \citet[Definition~2.2 and Proposition~2.1]{hallindelbarriocuestaalbertosmatran2021} choose so that the center-outward rank of an outcome $Y$ has this distribution whenever $Y$ has a density, the quantile region of order $\tau \in (0,1)$ consists of the outcomes whose rank lies in the closed ball of radius $\tau$, and it has mass $\tau$ under the distribution of $Y$. The sets $B_r = \{ z \in \Delta^{d-1} : \rho(z) \le r \}$, $r \ge 0$, are convex and nested and play the r\^ole of these balls: the quantile region $T(B_r)$ consists of the products bought by the consumers in $B_r$, an identified fraction $\mu(B_r)$ of the population, and the quantile contour $T(\{ \rho = r \})$, the counterpart of the sphere of radius $\tau$, consists of the products bought by the consumers at distance $r$ from the center. Every region contains the product $T(z^{\ast})$ of the central consumer.

To make her choice, a consumer compares every product with the one that she ends up buying: at the prices $P$, a unit of utility costs her at least her \emph{unit cost} $F(z) = \min_q P(q) \langle z, q \rangle$, her overspending on a product $q$, $\log \left( P(q) \langle z, q \rangle / F(z) \right) \ge 0$, is the \emph{market divergence} (Section~\ref{sec:duality}) between her and that product, and she buys a product that minimizes her overspending, which is zero at that product. Defined by the same formula for every vector $z$ with positive entries, the unit cost $F : \R^d_{>0} \to (0,\infty)$ is the support function of the convex set $K = \overline{\operatorname{conv}} \{ P(q)\, q \} + \R^d_{+}$, and the scaled product $P(q)\, q$ of the product $q$ that she buys is its gradient $\nabla F(z)$ (Shephard's lemma), the boundary point of $K$ with normal $z$. The Hessian matrix $\nabla^2 F(z)$ records how this product changes from one consumer to the next: it is the matrix of substitution effects of consumer theory, and the negative Hessian divided by the unit cost, $g(z) = -\nabla^2 F(z) / F(z)$, is the metric of the market divergence between neighboring consumers (\citealp[Proposition~4.4]{palwong2018}; \citealp[Section~2.3.4]{navas2026}).

With a continuum of products, property (ii) in differential form states that the tightness of the product $T(z)$, the ratio of the density of consumers at $z$ to the density of supply at $T(z)$, equals, up to an explicit factor, the determinant of $g(z)$ on the directions tangent to $\Delta^{d-1}$; the comparative statics of Section~\ref{sec:clearing} come from a linearization of this equation. Geometrically, this determinant is, up to powers of $F$ and $|z|$, the reciprocal of the Gauss curvature of the boundary of $K$, so that market clearing prescribes the curvature (with finitely many products, the mass of the normals at each vertex of $K$): ceteris paribus, the boundary is flatter where the market is tighter.

If the population has a density and finitely many products are offered, the Walrasian excess demand of the market is the gradient of a concave function of the logarithms of the prices, the products are gross substitutes, and equilibrium prices exist; for such a population and a supply on the open simplex, they exist by the theorem of \citet[Theorem~1]{schneider2024}, who solves for pseudo-cones (the unbounded convex sets of the market) the Gauss image problem, which extends the problem of \citet{aleksandrov1942} of prescribing the Gauss curvature of a convex set. For every supply, equilibrium prices are unique up to the num\'eraire when the population charges every open set of consumers. With a continuum of goods, a product is a density of contents, and by Theorem~\ref{thm:continuum}, equilibrium prices exist for every supply if the scarcity prices of all consumers lie between two positive bounds; they are unique up to the num\'eraire if, in addition, the support of the population is convex and the support of the supply is compact, and the allocation is again a quantile function if the population has conditional densities along sufficiently many directions.

If each consumer spends her budget on the product that she prefers, instead of buying one unit, her ranking of the products follows from homotheticity. The market then clears in value, and the allocation is the quantile function of the supply in value relative to the population weighted by budgets, both identified from expenditures and revenues (Section~\ref{sec:units}). If the logarithm of the utility of every unit of every product has in addition an extreme-value shock of scale $t$, as in the logit model, the minimum in the unit cost becomes a power mean of order $a = -1/t$ of the costs $P(q) \langle z, q \rangle$, that is, a CES aggregate, and this market is the entropic regularization of the optimal-transport problem (Section~\ref{sec:units}). With finitely many products, it is a mixed logit model whose mixing distribution is the population, identified from budget shares (Section~\ref{sec:units}). When prices are not observed, the existence of prices at which every observed purchase is a best choice is equivalent to cyclical monotonicity for the cost $c$ (Section~\ref{sec:quantile}). For products that contain every good, this condition, in terms of value shares, is the multiplicative cyclical monotonicity of \citet[Definition~2]{palwong2016}, and with the scarcity prices in the place of prices, it is the homothetic axiom of revealed preference of \citet[Theorem~2]{varian1983}. With income effects, that is, when wealth affects what a consumer chooses, the equilibrium allocation is in general not an optimal-transport map whose potential is the price system (Section~\ref{sec:limits}).

%% file: paper_c_sec_ii.tex
\section{Equilibrium under a budget constraint}\label{sec:market}

The economy has $d \ge 2$ goods with prices $p \in \R^d_{>0}$,\footnote{The prices $p$ are those of the goods outside the market under study, at which her budget shares are measured, and not the prices $P(q)$ of the products in that market; $p$ only fixes the units in which the contents of products are measured.} and a consumer with wealth $w > 0$ has homothetic preferences on bundles $x \in \R^d_{>0}$: if she prefers $x$ to $x'$, she prefers $tx$ to $tx'$ for every $t > 0$. Her budget shares at wealth $1$, $s_i = p_i x_i$ ($i = 1, \dots, d$) with $x$ a ``best'' bundle, are thus her shares at every wealth (if $x$ is a best bundle for her at wealth $1$, then $wx$ is a best bundle at wealth $w$), and at the prices $p$ she is characterized by the point $s$ of the open simplex $\Delta^{d-1}$ (she buys every good).

Let her preferences be represented by a utility $u : \R^d_{>0} \to (0,\infty)$ that is homogeneous of degree one, $u(tx) = t\,u(x)$; they are then homothetic and locally nonsatiated, with more of a composition preferred to less ($u(tx) > u(x)$ for every $t > 1$). A bundle $x$ is the quantity $e^{\ell}$, $\ell = \log(x_1 + \dots + x_d)$, of its composition $q = x / (x_1 + \dots + x_d) \in \Delta^{d-1}$, and $\log u(e^{\ell} q) = \ell + \log u(q)$. Her utility is thus quasilinear in the logarithm of the quantity: $\ell$ plays the r\^ole of money, and $\log u(q)$ is the utility of the composition. Wealth multiplies every affordable quantity by the same factor, so it adds $\log w$ to $\ell$ \textit{for every composition}, and the composition that she prefers among those offered does not depend on her wealth.

Homothetic preferences are preserved by the homotheties $x \mapsto tx$, $t > 0$, which multiply wealth by $t$ at all prices, and quasilinear preferences are preserved by the translations along money, which add the same amount to wealth at all prices. Up to a shift of the origin, these are the only maps of bundles that act on budget sets as changes of wealth: if $d \ge 2$, every homeomorphism of $\R^d$ that maps each budget set $\{ x : \langle p, x \rangle \le w \}$ with $p \in \R^d_{>0}$ onto a budget set at the same prices has the form $x \mapsto tx + v$, with $t > 0$ and $v \in \R^d$ (Lemma~\ref{lem:wealth}). Such a map changes wealth from $w$ to $tw + \langle p, v \rangle$, which is the same at all prices if and only if $v = 0$ or $v$ is an amount of a good whose price is fixed at one, and for $t \neq 1$, the second case is a homothety with respect to an amount of money.

With every good measured in its \emph{normalized unit}, the unit that costs $1$ at the prices $p$, her bundle at wealth $1$ is $s$ itself. A consumer with the symmetric Cobb-Douglas utility $(x_1 \cdots x_d)^{1/d}$ and a budget $w$ at the prices $z$ maximizes $\sum_i \log x_i$ subject to $\langle z, x \rangle = w$, and by the first-order conditions $x_i^{-1} = \lambda z_i$, she spends the same amount $z_i x_i = w/d$ on every good. The quantities $x_i = w/(d z_i)$ that she buys are thus inversely proportional to the prices, and she buys the composition $s$ at the prices $z = \iota(s)$, $\iota(s)_i = s_i^{-1} / \sum_j s_j^{-1}$, the \emph{scarcity prices} of the consumer $s$, at which the goods that are scarce in $s$ are expensive. The map $\iota : \Delta^{d-1} \to \Delta^{d-1}$ takes quantities to prices and prices back to quantities, so that $\iota(\iota(s)) = s$, and its fixed point is the consumer $z^{\ast} = (1/d, \dots, 1/d)$ with equal budget shares and equal scarcity prices.

A quantity $e^{\ell}$ of a composition $q$ in the closed simplex $\overline{\Delta}^{d-1} = \{ q \in \R^d : q_i \ge 0,\ q_1 + \dots + q_d = 1 \}$, which also contains the compositions that lack some goods, costs $e^{\ell} \langle z, q \rangle$ at her scarcity prices, and the \emph{cost} of the composition $q$ to consumer $z$ is $c : \Delta^{d-1} \times \overline{\Delta}^{d-1} \to \R$, $c(z,q) = \log \langle z, q \rangle$. Since $\log \langle \lambda z, q \rangle = \log \langle z, q \rangle + \log \lambda$ for $\lambda > 0$, only the ratios of the scarcity prices matter when she compares compositions; the normalization $\langle z, \mathbf 1 \rangle = 1$ makes the basket with one normalized unit of each good their unit of account. The compositions of cost at most $\log w$ are those of which a unit quantity is affordable with a budget $w$ at her scarcity prices, $\{ q : c(z,q) \le \log w \} = \{ q : \langle z, q \rangle \le w \}$, so that the sets of bounded cost are budget sets. For the consumer $z^{\ast}$ with equal scarcity prices, $c(z^{\ast}, q) = -\log d$ for every composition $q$, because the contents of $q$ sum to one.

The \emph{population} $\mu$ is the distribution of scarcity prices among consumers, a Borel probability measure on $\Delta^{d-1}$: it is the distribution of $z = \iota(s)$ when $s$ is the vector of budget shares of a consumer drawn at random. Inside the market under study, what a consumer buys depends on which products are on offer, so, in order to identify the distribution $\mu$ without data from that market (Section~\ref{sec:quantile}), her budget shares are taken from how she spends \emph{outside} it, as recorded, for instance, in household surveys. When $\mu$ is the uniform distribution on $\Delta^{d-1}$, $z$ is distributed as $E / (E_1 + \dots + E_d)$, with $E = (E_1, \dots, E_d)$ a vector of independent standard exponential variables. Then $-\log z_k = -\log E_k + \log(E_1 + \dots + E_d)$, where the variables $-\log E_k$ are independent standard Gumbel variables and $\log(E_1 + \dots + E_d)$ is the same for all goods.

A product is a bundle of the $d$ goods sold in a fixed composition: a unit of the product with composition $q \in \overline{\Delta}^{d-1}$ contains $q_i$ normalized units of good $i$. Since each consumer buys one unit of one product \citep[p.~38]{rosen1974}, the market has as many units as consumers, and the exogenous \emph{supply} $\nu$, the distribution of the compositions of the units on offer, is a Borel probability measure on $\overline{\Delta}^{d-1}$. The model assumes that every product contains every good, so that $\nu$ is concentrated on $\Delta^{d-1}$, or that finitely many products are offered, some of which may lack goods (as the single goods of discrete choice do).

The products are offered at prices given by a map $P$ from the compositions on offer to $(0,\infty)$, and with $\psi = -\log P$, consumer $z$ buys a product that minimizes $c(z,q) - \psi(q)$, that is, the cost $P(q) \langle z, q \rangle$ of a unit of utility derived from $q$. She ranks products in this way if she spends her budget on one of them and her utility is proportional to the quantity that she buys, the latter being the only property of homothetic preferences that the equilibrium uses; under unit demand, the ranking is an assumption.\footnote{With one unit of $q$, she obtains $1/\langle z, q \rangle$ units of utility and keeps $w - P(q)$ of her budget, and homotheticity does not determine how she trades the two: if her utility is linear in the money kept, she maximizes $1/\langle z, q \rangle - P(q)$, as in the quasilinear theory. If she spends her budget on the product instead, $w$ buys $w/P(q)$ units with utility $w / (P(q) \langle z, q \rangle)$, and the ranking does not depend on $w$.} The unit of a product does not affect her choice: in a unit $m > 0$ times as large, $q$ costs $mP(q)$ and provides $m$ times the utility. The scarcity prices are the only personal prices that do not depend on how the goods are priced: let a unit of utility derived from $q$ cost her $P(q) \langle \lambda(s), q \rangle$, with a map $\lambda : \Delta^{d-1} \to (0,\infty)^d$ that is symmetric in the goods, and let her ranking not change when the goods are re-priced, which multiplies her shares and all contents componentwise by some $a \in (0,\infty)^d$ before normalization; then $a_j \lambda_j(s^a)$ is proportional to $\lambda_j(s)$ for her new shares $s^a$, and for $a_j = 1/s_j$, which makes $s^a = z^{\ast}$, the proportionality becomes $\lambda_j(s) \propto \lambda_j(z^{\ast}) / s_j \propto 1/s_j$, that is, $\lambda(s) \propto z$.

An \emph{equilibrium} is a pair $(\psi, T)$ of a price system $\psi : \operatorname{supp} \nu \to \R$ on the compositions on offer and an allocation $T : \Delta^{d-1} \to \operatorname{supp} \nu$ such that (i) for $\mu$-almost every consumer $z$, the product $T(z)$ minimizes $c(z,q) - \psi(q)$ over $q \in \operatorname{supp} \nu$, and (ii) $T_{\#} \mu = \nu$, that is, $\mu(T^{-1}(B)) = \nu(B)$ for every Borel set $B \subset \overline{\Delta}^{d-1}$: the consumers who buy products in $B$ have the mass of the supply in $B$. If $(\psi, T)$ is an equilibrium, so is $(\psi + k, T)$ for every $k \in \R$, which multiplies all prices by $e^{-k}$, a change of the num\'eraire.

Properties (i) and (ii) are those of the quantile function of $\nu$ relative to $\mu$ for the cost $c$ (Section~\ref{sec:intro}), so the equilibrium allocation $T$ is this quantile function and $\psi$ is its potential. When the integrals are finite, $T$ solves the primal problem of optimal transport, $\int c(z, T(z))\, d\mu(z) \le \int c(z, S(z))\, d\mu(z)$ for every map $S : \Delta^{d-1} \to \operatorname{supp} \nu$ with $S_{\#} \mu = \nu$, and the pair $(\varphi, \psi)$, with $\varphi = \log F$ the logarithm of the unit cost $F(z) = \min_q P(q) \langle z, q \rangle$ of consumer $z$, that is, $\varphi(z) = \min_q \left( c(z,q) - \psi(q) \right)$, solves the dual problem of maximizing $\int \varphi \, d\mu + \int \psi \, d\nu$ over pairs of functions with $\varphi(z) + \psi(q) \le c(z,q)$ (Section~\ref{sec:duality}).

%% file: paper_c_sec_iii.tex
\section{Market divergence from Shephard's duality}\label{sec:duality}

In the dual problem of Section~\ref{sec:market}, the potential of consumer $z \in \Delta^{d-1}$ is the logarithm of her unit cost: at the prices $P$, a unit of utility derived from product $q$ costs her $P(q) \langle z, q \rangle$, and her unit cost, the unit expenditure function of consumer theory, is the infimum of these costs over the products on offer, $F(z) = \inf_{q \in \operatorname{supp} \nu} P(q) \langle z, q \rangle$, which in an equilibrium is attained at her product $T(z)$ for $\mu$-almost every $z$. Let the prices be bounded away from zero, $\inf_q P(q) > 0$, as they are in every equilibrium;\footnote{If $\inf_q P(q) = 0$, then $F(z) = 0$ for every consumer $z$, since $P(q) \langle z, q \rangle \le P(q) \max_i z_i$, whereas $P(q) \langle z, q \rangle > 0$ for every product $q$; no consumer then has a best product, and condition (i) of the definition of an equilibrium in Section~\ref{sec:market} fails.} then $F$ maps $\Delta^{d-1}$ to $(0,\infty)$, because $\langle z, q \rangle \ge \min_i z_i$ for every composition $q$. The same formula defines $F(z)$ for every vector $z \in \R^d_{>0}$ with positive entries, including scarcity prices that are not normalized to sum to one, and multiplying all scarcity prices by a factor $t > 0$ multiplies $P(q) \langle z, q \rangle$ by $t$ for every product $q$, so that $F(tz) = t F(z)$. The function $F : \R^d_{>0} \to (0,\infty)$ so obtained, homogeneous of degree one, is determined by its values on $\Delta^{d-1}$, $F(z) = \langle z, \mathbf 1 \rangle F(z / \langle z, \mathbf 1 \rangle)$, and on $\R^d_{>0}$, unlike on $\Delta^{d-1}$, the scarcity price of one good can vary while the others stay fixed, so that the partial derivatives of $F$, the entries of its gradient $\nabla F(z)$, are defined wherever $F$ is differentiable.

The unit cost is the support function of the set $K = \overline{\operatorname{conv}} \{ P(q)\, q : q \in \operatorname{supp} \nu \} + \R^d_{+}$ of Section~\ref{sec:intro}, which consists of the bundles that are componentwise at least as large as some mixture of the products scaled by their prices: $F(z) = \min_{y \in K} \langle z, y \rangle$ for $z \in \R^d_{>0}$.\footnote{The minimum is attained because the points $y \in K$ with $\langle z, y \rangle \le F(z) + 1$ form a closed and bounded set, their entries satisfying $0 \le y_i \le (F(z) + 1)/z_i$.} Indeed, at the scaled product $P(q)\, q$, the linear function $y \mapsto \langle z, y \rangle$ on $\R^d$ takes the value $P(q) \langle z, q \rangle$, the cost of a unit of utility derived from $q$, at a mixture of scaled products it takes the same mixture of these costs, and adding a vector of $\R^d_{+}$ does not lower it. A consumer whose utility derived from several products were the sum of their utilities would thus not lower her cost by combining products. The set $K$ is closed and convex, it does not contain the origin, since the entries of each of its points sum to at least $\inf_q P(q) > 0$, and $tK \subseteq K$ for $t \ge 1$, since $ty = y + (t-1)y$ with $(t-1)y \in \R^d_{+}$. It is thus a pseudo-cone \citep[Section~2]{schneider2024}, and its recession cone, the set of vectors $v$ with $y + tv \in K$ for every $y \in K$ and every $t \ge 0$, is $\R^d_{+}$, because adding goods to a point of $K$ keeps it in $K$ and $K \subset \R^d_{+}$. The cone $\R^d_{+}$ is proper, that is, closed, convex, pointed and with interior points, as the existence theorem of Schneider used in Section~\ref{sec:clearing} requires.

Since $F$ is concave, as an infimum of linear functions, it is differentiable at almost every $z \in \R^d_{>0}$ \citep[Theorem~25.5]{rockafellar1970}, and if consumer $z$ has a best product $q$ at such a point, then $\nabla F(z) = P(q)\, q$ (Shephard's lemma), because the function $x \mapsto \langle x, P(q)\, q \rangle - F(x)$ is nonnegative on $\R^d_{>0}$ and vanishes at $z$, so that its gradient vanishes there. The derivative $\partial F(z) / \partial z_i = P(q)\, q_i$ of her unit cost with respect to the scarcity price of good $i$ is thus the price of her product times its content of good $i$, as the derivative of an expenditure function with respect to the price of a good is the compensated demand for that good. Geometrically, $P(q)\, q$ is the point at which the hyperplane with normal $z$ supports $K$, and the consumers for whom $q$ is a best product form the normal cone of $K$ at $P(q)\, q$ (the vectors $x$ for which $\langle x, \cdot \rangle$ attains its minimum over $K$ at this point), intersected with $\Delta^{d-1}$. In terms of shares, Shephard's lemma states that the share $z_i q_i / \langle z, q \rangle$ of good $i$ in the value of her product at her scarcity prices is $z_i\, \partial \log F(z) / \partial z_i$, the portfolio map that \citet[Definition~2.4 and equation~(1.4)]{palwong2018} generate from the exponentially concave function $\varphi = \log F$, with the scarcity prices in the place of their market weights.\footnote{The function $\varphi$ is exponentially concave because $e^{\varphi} = F$ is concave, and the formula $z_i \left( 1 + \nabla \varphi(z) \cdot (e_i - z) \right)$ of \citet[equation~(1.4)]{palwong2018}, with $e_i$ the $i$th standard basis vector of $\R^d$, reduces to $z_i\, \partial \varphi(z) / \partial z_i$ because $\nabla \varphi(z) \cdot z = 1$ by the homogeneity of $F$.}

The unit cost also determines a price for every composition $q \in \overline{\Delta}^{d-1}$ (offered or not): the willingness to pay of consumer $z$ for $q$ is $F(z) / \langle z, q \rangle$, the price at which a unit of utility derived from $q$ costs her as much as her unit cost, and the maximum willingness to pay of all consumers, $\hat P(q) = \sup_{z} F(z) / \langle z, q \rangle$, is the hedonic price of $q$, the counterpart, with ratios in the place of differences, of the maximum willingness to pay of \citet[Proposition~2 and p.~328]{chiapporimccannnesheim2010}; since $F(z) \le P(q) \langle z, q \rangle$, it equals $P(q)$ for every product on offer that is a best product for some consumer.

\begin{proposition}[Shephard's duality as copolarity]\label{prop:copolarity}
Let $P$ be a price system with $\inf_q P(q) > 0$, and let $\hat P : \overline{\Delta}^{d-1} \to (0, \infty]$ be its hedonic price. Then $F(z) \le \hat P(q) \langle z, q \rangle$ for every $z \in \R^d_{>0}$ and every $q \in \overline{\Delta}^{d-1}$, and $F$ and $\hat P$ are the largest and the smallest functions, respectively, for which this inequality holds:\footnote{Let $\mathcal P$ be the set of functions from $\overline{\Delta}^{d-1}$ to $[0, \infty]$ and $\mathcal F$ the set of functions from $\R^d_{>0}$ to $[0, \infty]$, both ordered pointwise. The map from $\mathcal P$ to $\mathcal F$ that takes $P$ to $F_P(z) = \inf_q P(q) \langle z, q \rangle$ and the map from $\mathcal F$ to $\mathcal P$ that takes $G$ to $\hat P_G(q) = \sup_z G(z) / \langle z, q \rangle$ satisfy $G \le F_P$ if and only if $\hat P_G \le P$, that is, they form a Galois connection, and $F = F_P$ and $\hat P = \hat P_F$. \citet[Section~3.1, Proposition~1 and Remark~3]{noldekesamuelson2018} use Galois connections in the place of conjugate duality when utility is not quasilinear; homothetic utility is quasilinear in the logarithm of the quantity, and this connection is the $c$-conjugacy of Proposition~\ref{prop:copolarity}.} $F(z) = \inf_q \hat P(q) \langle z, q \rangle$ and $\hat P(q) = \sup_z F(z) / \langle z, q \rangle$. Geometrically, $F$ is the support function of $K$ and $\hat P$ its radial function. If $F$ is extended to $\R^d_{+}$ by $F(z) = \inf_{y \in K} \langle z, y \rangle$, the copolar set of $K$ is $K^{\ast} = -\{ z \in \R^d_{+} : F(z) \ge 1 \}$. In logarithms, $\varphi^c = -\log \hat P$ and $\varphi = (-\log \hat P)^c$ for the cost $c(z,q) = \log \langle z, q \rangle$, where $f^c(q) = \inf_z ( c(z,q) - f(z) )$ and $g^c(z) = \inf_q ( c(z,q) - g(q) )$.
\end{proposition}

\begin{proof}
Geometrically, $\hat P(q) = \min \{ t > 0 : tq \in K \}$, with $\min \emptyset = \infty$, is the radial function of $K$ (on the simplex instead of the unit sphere), and its reciprocal, Shephard's distance function of $K$, and the unit cost determine each other, $1 / \hat P(q) = \inf_z \langle z, q \rangle / F(z)$ and $F(z) = \inf_q \hat P(q) \langle z, q \rangle$ (Shephard's duality; \citealp[Section~2]{schneider2024}). In logarithms, these are the $c$-transforms for the cost $c$, $-\log \hat P = \varphi^c$ and $\varphi = (-\log \hat P)^c$, so that $-\log \hat P$ extends the product potential $\psi$ from the products that some consumer buys to every composition. Since $1 / \hat P(q)$ is also the infimum of $\langle z, q \rangle$ over the set $-K^{\ast} = \{ z \in \R^d_{+} : \langle z, y \rangle \ge 1 \text{ for every } y \in K \}$, where $K^{\ast}$ is the copolar set of $K$ \citep[Section~2]{schneider2024}, Shephard's duality, copolarity \citep[equation~(5)]{schneider2024} and the $c$-conjugacy of \citet[Section~3.1]{palwong2018} are one operation.\footnote{In coordinates of the simplex, the cost (1.7) of \citet{palwong2018} is $\log \sum_i p_i / r_i$ up to terms that depend on only one of $p$ and $r$, and since $\sum_i z_i / \iota(q)_i = \langle z, q \rangle \sum_j q_j^{-1}$, it is $c(z,q)$ up to such terms for $p = z$ and $r = \iota(q)$ with $q \in \Delta^{d-1}$; potentials $(f, g)$ are $c$-conjugate if and only if they are conjugate for that cost after these terms are added to them.}
\end{proof}

In the quasilinear market of Section~\ref{sec:intro}, the same structure exists with sums in the place of products: the surplus $f$ and the price $f^{\ast}$ satisfy $\langle u, y \rangle \le f(u) + f^{\ast}(y)$, with equality at the product bought, each is the smallest function for which this inequality holds given the other, and the passage from one to the other is the Legendre transform (Table~\ref{tab:markets}). \citet[Theorem~1]{artsteinavidanmilman2009} show that, up to linear terms, the Legendre transform is the only order-reversing involution on lower semicontinuous convex functions, and \citet[Corollary~1.2]{xulileng2023} show that, up to linear maps, copolarity is the only inclusion-reversing involution on closed pseudo-cones. Each market thus uses the only duality of its class of convex objects: convex functions if wealth acts on bundles by addition, pseudo-cones if it acts by multiplication. In both, the duality pairs the price system with the consumers' side of the equilibrium, the surplus or the unit cost, and the allocation is the quantile function of the supply relative to the population; in the homothetic market, the population is identified (Section~\ref{sec:quantile}).

For every map $S : \Delta^{d-1} \to \operatorname{supp} \nu$ with $S_{\#} \mu = \nu$ and every pair $(\varphi', \psi')$ with $\varphi'(z) + \psi'(q) \le c(z,q)$, $\int c(z, S(z))\, d\mu(z) \ge \int \varphi'\, d\mu + \int \psi'\, d\nu$, with equality for $S = T$ and $(\varphi', \psi') = (\varphi, \psi)$, because $\varphi(z) + \psi(T(z)) = c(z, T(z))$ for $\mu$-almost every $z$ by condition (i) of the definition of equilibrium; hence $T$ solves the primal problem and $(\varphi, \psi)$ the dual problem of Section~\ref{sec:market}. Consumer $z$ derives the utility $1 / \langle z, q \rangle$ from a unit of $q$ (Section~\ref{sec:market}), and its logarithm is minus the cost $c(z,q)$, so that the primal problem is the maximization of the total logarithmic utility $\int \log (1 / \langle z, S(z) \rangle)\, d\mu(z)$ over the allocations $S$ that clear the market. The first welfare theorem thus holds in this market: every equilibrium allocation maximizes total logarithmic utility. The criterion does not depend on the unit in which the utility of each consumer is measured, because a change of that unit adds a constant to her term.

In the dual problem, the constraint states that at the prices $e^{-\psi'}$, a unit of utility derived from any product costs consumer $z$ at least $e^{\varphi'(z)}$, and at the equilibrium pair $(\varphi, \psi)$ this lower bound is her unit cost $F(z)$. The equality of the two values splits the total logarithmic utility of the equilibrium allocation into $\int \log (1 / F)\, d\mu$, the total logarithmic utility that a unit of money buys the consumers, and $\int \log P\, d\nu$, the total logarithmic price of the supply. Conversely, since the two problems have the same value, every solution $T'$ of the primal problem and $(\varphi', \psi')$ of the dual problem satisfy $\varphi'(z) + \psi'(T'(z)) = c(z, T'(z))$ for $\mu$-almost every $z$, so that $(\psi', T')$ is an equilibrium. An allocation that clears the market is thus an equilibrium allocation if and only if it maximizes total logarithmic utility, and the equilibrium price systems are the second components of the solutions of the dual problem.

The slack of the dual constraint at the equilibrium potentials is the \emph{market divergence} between consumer $z$ and product $q$,
\begin{equation}\label{eq:market-divergence}
D(z, q) = c(z,q) - \varphi(z) - \psi(q) = \log \frac{P(q) \langle z, q \rangle}{F(z)} \ge 0,
\end{equation}
her overspending on $q$, which vanishes if and only if $q$ is a best product for her. At the product $T(z)$ of another consumer, Shephard's lemma $P(T(z))\, T(z) = \nabla F(z)$ and the identity $\langle \nabla F(z), z \rangle = F(z)$, which follows from the homogeneity of $F$, yield
\begin{equation}\label{eq:market-ldiv}
D(z', T(z)) = \log \frac{\langle \nabla F(z), z' \rangle}{F(z')} = \log \left( 1 + \nabla \varphi(z) \cdot (z' - z) \right) - \left( \varphi(z') - \varphi(z) \right),
\end{equation}
the L-divergence of the exponentially concave function $\varphi = \log F$ \citep[equation~(1.3)]{palwong2018}, written $D_{\varphi}[z' : z]$ in \citet[Section~2.3.2]{navas2026}. It vanishes if and only if $T(z)$ is also a best product for $z'$, in particular whenever $z$ and $z'$ buy the same product, and it is not symmetric in $z$ and $z'$.

If $F$ is twice differentiable at $z$, the expansion $F(z + v) = F(z) + \langle \nabla F(z), v \rangle + \tfrac{1}{2} v^{\top} \nabla^2 F(z)\, v + o(|v|^2)$ in \eqref{eq:market-ldiv} shows that consumer $z + v$, buying the product of $z$, overspends by
\begin{equation}\label{eq:market-metric}
D(z + v, T(z)) = \tfrac{1}{2}\, v^{\top} g(z)\, v + o(|v|^2), \qquad g(z) = -\frac{\nabla^2 F(z)}{F(z)}.
\end{equation}
The matrix $g(z)$ is positive semidefinite, because $F$ is concave, and it satisfies $g(z)\, z = 0$, because $F$ is homogeneous of degree one. If, on an open set $U$ of consumers, $F$ is twice continuously differentiable and $g$ is positive definite on the directions tangent to $\Delta^{d-1}$, then $g$ is the Riemannian metric on $U$ that the L-divergence of $\varphi = \log F$ induces \citep[Proposition~4.4]{palwong2018}, \citep[Section~2.3.4]{navas2026}. The Hessian $\nabla^2 F(z)$ is the derivative of the map $z \mapsto \nabla F(z) = P(T(z))\, T(z)$ from consumers to scaled products, and it has the three properties of the matrix of substitution effects of consumer theory: it is symmetric, negative semidefinite and satisfies $\nabla^2 F(z)\, z = 0$. Geometrically, its eigenvalues on the directions orthogonal to $z$ are, up to sign and the factor $|z|^{-1}$, the principal radii of curvature of the boundary of $K$ at $\nabla F(z)$ \citep[Section~2.5]{schneider2014}. Since the equilibrium prices are the solutions of the dual problem, market clearing relative to the population and the maximization of total logarithmic utility determine the same metric: the reference chooses the metric through clearing, and the welfare statement is the same choice seen from the primal problem. With finitely many products, $F$ is piecewise linear, $g$ vanishes wherever it is defined, and the curvature of the boundary of $K$ is concentrated at its vertices, which are scaled products (Section~\ref{sec:clearing}).

The distance $\rho(z)$ of consumer $z$ from the center (Section~\ref{sec:intro}) is her overspending, in a benchmark economy, on the product of the central consumer $z^{\ast}$: in this economy, the products on offer are the budget compositions of the consumers, $\nu = \iota_{\#} \mu$, and a composition $q$ has the price $P_0(q) = 1 / \mathrm{GM}(q)$, the reciprocal of the geometric mean $\mathrm{GM}(q) = (q_1 \cdots q_d)^{1/d}$ of its contents. By the inequality between the arithmetic and the geometric mean, $\langle z, q \rangle \ge d\, \mathrm{GM}(z)\, \mathrm{GM}(q)$, with equality if and only if $z_i q_i$ is the same for every good, that is, $q = \iota(z)$: consumer $z$ buys the product whose composition is her vector of budget shares, her unit cost is $F_0(z) = d\, \mathrm{GM}(z)$, and $(\log \mathrm{GM}, \iota)$ is an equilibrium. The central consumer $z^{\ast}$ buys the balanced composition $z^{\ast}$, and since $P_0(z^{\ast}) = d$ and $\langle z, z^{\ast} \rangle = \mathrm{AM}(z)$, the overspending of consumer $z$ on it is
\begin{equation}\label{eq:benchmark-distance}
D_0(z, z^{\ast}) = \log \frac{\mathrm{AM}(z)}{\mathrm{GM}(z)} = \rho(z).
\end{equation}
The metric $g_0 = -\nabla^2 F_0 / F_0$ of the benchmark economy is $1/d$ times the Aitchison metric of the simplex, the flat geometry of compositional data \citep[Section~2.3.5]{navas2026}.

%% file: paper_c_sec_iv.tex
\section{Market clearing as prescribed curvature}\label{sec:clearing}

Since the unit cost $F$ is the support function of $K$, a product $q$ on offer is a best product for consumer $z$ if and only if the hyperplane with normal $z$ supports $K$ at the scaled product $P(q)\,q$ (Section~\ref{sec:duality}). A consumer $z$ with two best products is thus one for whom the hyperplane with normal $z$ supports $K$ at two points, and the consumers for whom it supports $K$ at more than one point form a set of Hausdorff dimension at most $d-2$ \citep[Section~2, equation~(3)]{schneider2024}. Let $\mu(A) = 0$ for every Borel set $A \subset \Delta^{d-1}$ of Hausdorff dimension at most $d-2$, as is the case when $\mu$ has a density, so that, for $\mu$-almost every consumer $z$, the hyperplane with normal $z$ supports $K$ at a unique point and she has at most one best product. In an equilibrium, this point is $P(T(z))\,T(z)$, her product scaled by its price. Market clearing is therefore a condition on $K$: with $\alpha_K(B)$ the set of consumers $z$ for whom the hyperplane with normal $z$ supports $K$ at a point $tq$, with $t > 0$ and $q \in B$ (up to a set of mass zero, the buyers of the products in $B$),
\begin{equation}\label{eq:clearing}
\mu(\alpha_K(B)) = \nu(B) \quad \text{for every Borel set } B \subset \overline{\Delta}^{d-1}.
\end{equation}

\begin{figure}[htbp]
\centering
\includegraphics[width=\textwidth]{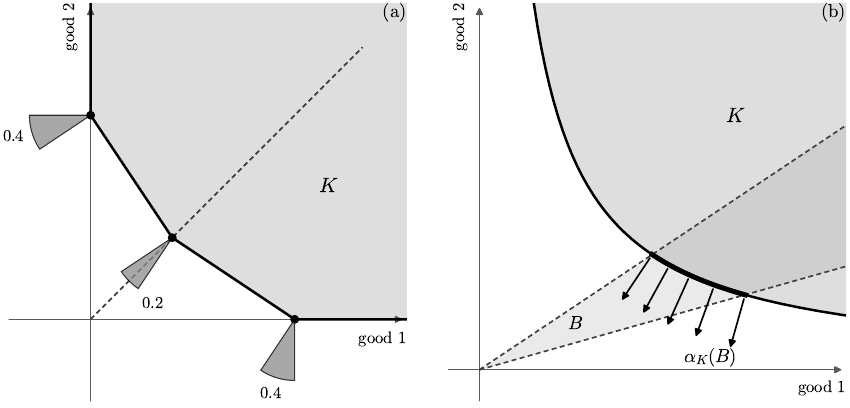}
\caption{Two goods: the set $K$ (gray), the rays of compositions (dashed) and the outer normals of the buyers. (a) The single good~1, the balanced bundle and the single good~2, at the prices $1$, $0.8$ and $1$; with the uniform population, their buyers have masses $0.4$, $0.2$ and $0.4$. (b) The benchmark economy of Section~\ref{sec:duality} and a set $B$ of compositions, with the normals $\alpha_K(B)$ of its buyers.}
\label{fig:cones}
\end{figure}

Condition~\eqref{eq:clearing} prescribes a curvature of the boundary of $K$: when the normals $-z/|z|$ of the consumers are uniformly distributed over the unit vectors with negative entries, $\mu(\alpha_K(B))$ is, up to a constant factor, the integral curvature of \citet{aleksandrov1942} of the boundary points of $K$ in the directions of $B$, the area of the unit normals at these points \citep[Section~1]{schneider2024}. For a general population, prescribing the measure $B \mapsto \mu(\alpha_K(B))$ is the Gauss image problem, whose solution for pseudo-cones by \citet[Theorem~1]{schneider2024} applies to a supply on the open simplex. With finitely many products, the curvature is concentrated at the vertices of $K$, and \eqref{eq:clearing} prescribes the mass of the normals at each vertex, that is, of the consumers who buy the product at that vertex (Figure~\ref{fig:cones}).

\begin{proposition}\label{prop:existence}
An equilibrium exists in each of the following cases.
\begin{enumerate}[label=(\alph*)]
\item The supply $\nu$ is concentrated on $\Delta^{d-1}$, and the population $\mu$ has a density.
\item The supply $\nu$ is concentrated on finitely many compositions in $\overline{\Delta}^{d-1}$, and $\mu(A) = 0$ for every Borel set $A \subset \Delta^{d-1}$ of Hausdorff dimension at most $d-2$.
\end{enumerate}
\end{proposition}

\begin{proof}
(a) Let $K$ be a pseudo-cone with recession cone $\R^d_{+}$. On the ray through a composition $q \in \Delta^{d-1}$, the only boundary point of $K$ is $\hat P(q)\,q$, because $tq$ lies in the open set $\hat P(q)\,q + \R^d_{>0} \subset K$ for $t > \hat P(q)$, and the outer unit normal of $K$ at a point at which the hyperplane with normal $z$ supports $K$ is $-z/|z|$. The normals of the consumers in $\alpha_K(B)$ thus form the radial Gauss image of the directions $\{ q/|q| : q \in B \}$ \citep[Section~1]{schneider2024}. As a distribution of these normals, the population has a density, so that it is a measure on the Lebesgue measurable sets that vanishes on the Borel sets of Hausdorff dimension $d-2$; the supply is a Borel measure on the directions with positive entries; both have mass one. By \citet[Theorem~1]{schneider2024}, some pseudo-cone $K$ with recession cone $\R^d_{+}$ satisfies \eqref{eq:clearing} for every Borel set $B \subset \Delta^{d-1}$. Let $P(q) = \hat P(q)$, the radial function of $K$, for the compositions $q$ on offer, and let $T(z)$ be the composition of the unique point at which the hyperplane with normal $z$ supports $K$. By \eqref{eq:clearing} for $B = \Delta^{d-1}$ and for $B = \Delta^{d-1} \setminus \operatorname{supp} \nu$, this point is $P(T(z))\,T(z)$ for $\mu$-almost every $z$; since every scaled product $P(q)\,q$ lies in $K$, $T(z)$ is a best product for $z$, and \eqref{eq:clearing} states that $T_{\#} \mu = \nu$.

(b) Let the products be $q_1, \dots, q_m \in \overline{\Delta}^{d-1}$, with supplies $\nu_k = \nu(\{q_k\}) > 0$, and for $\psi \in \R^m$ let
\begin{equation}\label{eq:dual-finite}
\Phi(\psi) = \int \left( \min_{k} \left( c(z, q_k) - \psi_k \right) - \min_{j} c(z, q_j) \right) d\mu(z) + \sum_{k=1}^{m} \nu_k \psi_k ,
\end{equation}
the objective $\int \varphi \, d\mu + \int \psi \, d\nu$ of the dual problem of Section~\ref{sec:market}, at the prices $P(q_k) = e^{-\psi_k}$ and with $\varphi = \log F$, minus the term $\min_j c(z, q_j)$ inside the integral, which does not depend on the prices. The integrand lies between $-\max_k \psi_k$ and $-\min_k \psi_k$, so that $\Phi$ is finite, although the cost is unbounded near the vertices of $\Delta^{d-1}$. The function $\Phi$ is concave, as an integral of minima of affine functions of $\psi$, and adding a constant to $\psi$, a change of the num\'eraire, does not change it. The consumers indifferent between $q_j$ and $q_k$ lie in the hyperplane $\{ z \in \R^d : \langle z, e^{-\psi_j} q_j - e^{-\psi_k} q_k \rangle = 0 \}$, whose intersection with $\Delta^{d-1}$ has dimension at most $d-2$, so that they have mass zero and $\partial \Phi(\psi) / \partial \psi_k = \nu_k - D_k(\psi)$, the supply of product $k$ minus the mass $D_k(\psi)$ of its buyers. Along $\psi + tv$, with $v \in \R^m$ not constant, the products $k$ with the largest $v_k$ become cheaper relative to the others, eventually every consumer buys one of them, and the derivative of $t \mapsto \Phi(\psi + tv)$ tends to $\sum_k \nu_k v_k - \max_k v_k$, which is negative because every $\nu_k$ is positive. On the hyperplane $\{ \psi : \psi_1 + \dots + \psi_m = 0 \}$, $\Phi$ thus decreases without bound along every ray and attains its maximum, at which $D_k = \nu_k$ for every $k$: the prices $e^{-\psi_k}$, with $T(z)$ the product that minimizes $c(z, q_k) - \psi_k$, form an equilibrium.
\end{proof}

With finitely many products, the market is an additive random utility model, in which product $k$ has the systematic utility $\psi_k$ and the shock $-\log \langle z, q_k \rangle$, and Proposition~\ref{prop:existence}(b) is the existence of the inversion of market shares. \citet[Appendix, p.~260]{berry1994} proves it, with uniqueness, when the market shares are differentiable, increasing in the own systematic utility and decreasing in every other; for single goods, these properties hold when $\mu$ has a positive and continuous density, whereas with bundles, the share of a product is locally constant in the price of another when the set of consumers indifferent between the two is empty. In the market, the functional that \citet[Definition~1]{schneider2024} minimizes in the proof of Theorem~1 is $\int \log P \, d\nu - \int \log F \, d\mu$ up to a constant, minus the objective of the dual problem, so that both existence arguments maximize this objective.

For two price systems that clear the market for the same population and supply, with unit costs $F_1$ and $F_2$, the ratio $r(z) = F_2(z) / F_1(z)$ is the cost-of-living index of consumer $z$ between them, the factor by which the cost of a unit of utility changes for her. Uniqueness up to the num\'eraire states that this index is the same for all consumers, and it holds when every open set of consumers has positive mass.

\begin{proposition}\label{prop:uniqueness}
Let $\mu(U) > 0$ for every nonempty open set $U \subset \Delta^{d-1}$, and let $(\psi_1, T_1)$ and $(\psi_2, T_2)$ be equilibria for the population $\mu$ and the supply $\nu$, with unit costs $F_1$ and $F_2$. Then $F_2 = kF_1$ for some $k > 0$, the prices of $\nu$-almost every product differ by the factor $k$, a change of the num\'eraire, and $T_1(z)$ is a best product for $z$ at the prices $e^{-\psi_2}$ for $\mu$-almost every $z$.
\end{proposition}

\begin{proof}
Let $P_i = e^{-\psi_i}$ and $r = F_2 / F_1$. If $q$ is a best product for $z$ at the prices $P_1$, then $F_1(x) \le P_1(q) \langle x, q \rangle$ for every $x$, with equality at $x = z$, so that $F_1(x) / F_1(z) \le \langle x, q \rangle / \langle z, q \rangle$; if $q$ is a best product for $y$ at the prices $P_2$, then likewise $F_2(x) / F_2(y) \le \langle x, q \rangle / \langle y, q \rangle$. With $x = y$ in the first inequality and $x = z$ in the second, their product is $F_1(y) F_2(z) \le F_1(z) F_2(y)$, that is, $r(z) \le r(y)$, and if $r(z) = r(y)$, both inequalities are equalities, so that $q$ is a best product for $z$ at the prices $P_2$ as well. Draw a product $q$ from $\nu$, then a buyer $z$ of $q$ in the first equilibrium and a buyer $y$ of $q$ in the second from the conditional distributions of the buyers of $q$: $z$ and $y$ have the distribution $\mu$, and $r(z) \le r(y)$, so that $r(z) = r(y)$ almost surely, and the set $A$ of consumers $z$ for whom $T_1(z)$ is a best product at the prices $P_1$ and $P_2$ has mass one.

A nonempty open set $U \subset \Delta^{d-1}$ disjoint from $A$ would have mass $\mu(U) \le 1 - \mu(A) = 0$, so $A$ is dense in $\Delta^{d-1}$, and the positive multiples of its points, which have the same best products, are dense in $\R^d_{>0}$. Let $F_1$ and $F_2$ be differentiable at $z \in \R^d_{>0}$, let $z_n = t_n a_n$, with $a_n \in A$ and $t_n > 0$, converge to $z$, and let $q_n = T_1(a_n)$. The scaled products $P_1(q_n)\, q_n$ and $P_2(q_n)\, q_n = r(z_n) P_1(q_n)\, q_n$ have entries at most $F_i(z_n) / \min_j z_{n,j}$, and, by the continuity of $F_1$ and $F_2$, their limit points are points of the closed sets $K_1$ and $K_2$ at which the hyperplane with normal $z$ supports these sets, that is, $\nabla F_1(z)$ and $\nabla F_2(z)$; hence $\nabla F_2(z) = r(z) \nabla F_1(z)$ and $\nabla \log r(z) = 0$. Since $F_1$ and $F_2$ are concave and positive, they are differentiable almost everywhere \citep[Theorem~25.5]{rockafellar1970}, and $\log r$ is locally Lipschitz with gradient zero almost everywhere on the connected open set $\R^d_{>0}$, so that $r$ is constant, $r = k$; then $P_2(T_1(z)) = k P_1(T_1(z))$ for $z \in A$, and since $(T_1)_{\#} \mu = \nu$, $P_2 = k P_1$ for $\nu$-almost every product.
\end{proof}

\citet[Theorem~2]{schneider2024} proves uniqueness up to dilatation for restricted pseudo-cones, whose outer unit normals all lie in the interior of the dual cone, by a comparison of two solutions that goes back to \citet{aleksandrov1942}; with finitely many products, the set $K$ also has outer normals on the boundary of the dual cone, at the points of its unbounded faces, whereas Proposition~\ref{prop:uniqueness} holds for every supply. The second part of the proof follows the argument of \citet[Proposition~7.18]{santambrogio2015} for the uniqueness of Kantorovich potentials when one of the measures charges the whole domain; the comparison $r(z) \le r(y)$ of the first part replaces the equality of the primal and dual values, which presupposes finite integrals of the cost.

By Proposition~\ref{prop:uniqueness}, the population and the supply identify the prices of $\nu$-almost every product up to the num\'eraire, and since almost every consumer has at most one best product, two equilibria have the same allocation, $T_1(z) = T_2(z)$ for $\mu$-almost every $z$. With finitely many products, let $\ell_k = \log P(q_k)$ be the log prices and $\Psi(\ell) = \Phi(-\ell)$, with $\Phi$ as in \eqref{eq:dual-finite}. By the proof of Proposition~\ref{prop:existence}(b), the excess demand $D(\ell) - \nu$, with $D_k(\ell)$ the mass of the buyers of product $k$ at the prices $e^{\ell_k}$, is the gradient of the concave function $\Psi$, and the equilibrium log prices are the points at which $\Psi$ attains its maximum. A consumer who prefers product $j$ to product $k$ still prefers it after the price of $k$ rises, so that $D_j$ is nondecreasing in $\ell_k$ for $j \ne k$: the products are gross substitutes. If $D$ is differentiable at $\ell$, its Jacobian matrix, the matrix of price effects, is the Hessian matrix of $\Psi$ at $\ell$: it is symmetric and negative semidefinite, and its rows sum to zero, because demand is invariant under a change of the num\'eraire. The symmetry is that of the compensated price effects of consumer theory, because wealth does not affect what a consumer chooses: price effects are substitution effects.

With a continuum of products, let the population and the supply have densities $f_\mu$ and $f_\nu$ on $\Delta^{d-1}$, with respect to Lebesgue measure in the coordinates $z_1, \dots, z_{d-1}$ and $q_1, \dots, q_{d-1}$. The ratio $\theta(z) = f_\mu(z) / f_\nu(T(z))$ of the density of consumers at $z$ to the density of supply at $T(z)$ measures the tightness of the product $T(z)$: it is large if the density of consumers at $z$ is high relative to the density of supply at $T(z)$. If $F$ is differentiable at $z$, Shephard's lemma $\nabla F(z) = P(T(z))\, T(z)$ (Section~\ref{sec:duality}) and $\langle T(z), \mathbf 1 \rangle = 1$ yield $P(T(z)) = \langle \nabla F(z), \mathbf 1 \rangle$ and $T(z) = \nabla F(z) / \langle \nabla F(z), \mathbf 1 \rangle$. If $F$ is twice continuously differentiable on an open set of consumers, $T$ is continuously differentiable on it. If $T$ is in addition one-to-one, property (ii) is, by the change of variables formula, the equation $f_\mu(z) = f_\nu(T(z))\, |J_T(z)|$, with $J_T(z)$ the Jacobian determinant of the map $(z_1, \dots, z_{d-1}) \mapsto (T_1(z), \dots, T_{d-1}(z))$. For the logarithmic cost, the tensor in condition (A3) of \citet[Section~2]{matrudingerwang2005}, on whose sign the regularity of optimal transport maps depends, vanishes identically \citep[Section~6.2]{khanzhang2020}. The equilibrium allocation is then smooth when the population, as a distribution of budget shares, and the supply are concentrated on smooth, strictly convex sets whose closures lie in $\Delta^{d-1}$, with smooth densities bounded away from zero and infinity on these sets \citep[Corollary~10]{khanzhang2020}.

\begin{proposition}\label{prop:tightness}
Let $U \subset \Delta^{d-1}$ be an open set of consumers such that $F$ is twice continuously differentiable at every $z \in U$ and $v^{\top} g(z)\, v > 0$ for every $z \in U$ and every nonzero direction $v$ tangent to $\Delta^{d-1}$, that is, $v \in \R^d$ with $\langle v, \mathbf 1 \rangle = 0$. Let $\det\nolimits_{\Delta} g(z)$ be the determinant of the matrix $G(z)$ of $g(z)$ with respect to the directions $e_1 - e_d, \dots, e_{d-1} - e_d$ of the coordinates $z_1, \dots, z_{d-1}$, with the entries $(e_i - e_d)^{\top} g(z)\, (e_j - e_d)$, $i, j = 1, \dots, d-1$. Then every consumer $z \in U$ is the only buyer of her product $T(z)$, and property (ii) holds for the products bought by the consumers in $U$ if and only if, for almost every $z \in U$,
\begin{equation}\label{eq:tightness}
\theta(z) = \langle z, T(z) \rangle^{d} \det\nolimits_{\Delta} g(z).
\end{equation}
\end{proposition}

\begin{proof}
Let $z \in U$, and suppose that $q = T(z)$ is a best product for a consumer $z' \neq z$ as well. The convex function $x \mapsto P(q) \langle x, q \rangle - F(x)$ is nonnegative and vanishes at $z$ and $z'$, hence on the segment between them, so that $t \mapsto F(z + tv)$, with $v = z' - z$, is linear on $[0, 1]$. Its second derivative at $t = 0$, $v^{\top} \nabla^2 F(z)\, v = -F(z)\, v^{\top} g(z)\, v$, then vanishes, which contradicts the hypothesis on $g(z)$, because $\langle v, \mathbf 1 \rangle = 0$. For a direction $v$ tangent to $\Delta^{d-1}$, the quotient rule applied to $T(z) = \nabla F(z) / \langle \nabla F(z), \mathbf 1 \rangle$, together with $\langle \nabla F(z), \mathbf 1 \rangle = P(T(z))$, $\nabla^2 F = -F g$ and $F(z) = \langle \nabla F(z), z \rangle = P(T(z)) \langle z, T(z) \rangle$, yields
\[
DT(z)\, v = \frac{\nabla^2 F(z)\, v - T(z) \langle \nabla^2 F(z)\, v, \mathbf 1 \rangle}{P(T(z))} = -\langle z, T(z) \rangle \left( g(z)\, v - T(z) \langle g(z)\, v, \mathbf 1 \rangle \right).
\]

The vector $u = \mathbf 1 - d z$ is tangent to $\Delta^{d-1}$, and $\langle g(z)\, v, \mathbf 1 \rangle = u^{\top} g(z)\, v$ for every $v \in \R^d$, because $g(z)$ is symmetric and $g(z)\, z = 0$. With respect to the vectors $e_1 - e_d, \dots, e_{d-1} - e_d$, the directions of the coordinates $z_1, \dots, z_{d-1}$ on $\Delta^{d-1}$, the matrix of the bilinear form $(v', v) \mapsto v'^{\top} DT(z)\, v$ on tangent vectors is therefore $-\langle z, T(z) \rangle\, (I - a b^{\top})\, G(z)$, with $a_i = \langle e_i - e_d, T(z) \rangle$ and $b_i = 1 - d z_i$, so that $u = \sum_{i<d} b_i (e_i - e_d)$. Since $\langle T(z), \mathbf 1 \rangle = 1$, the rank-one factor has the determinant $\det(I - a b^{\top}) = 1 - \langle b, a \rangle = 1 - \langle u, T(z) \rangle = d \langle z, T(z) \rangle$, and the matrix has the determinant $(-1)^{d-1} d \langle z, T(z) \rangle^{d} \det\nolimits_{\Delta} g(z)$. The same matrix is the product of two matrices. One is the Gram matrix with the entries $\langle e_i - e_d, e_j - e_d \rangle = 1 + \delta_{ij}$, whose determinant is $d$. The other is the Jacobian matrix of the map $(z_1, \dots, z_{d-1}) \mapsto (T_1(z), \dots, T_{d-1}(z))$, whose $j$th column holds the coordinates of $DT(z)(e_j - e_d)$ with respect to the vectors $e_k - e_d$. Hence $|J_T(z)| = \langle z, T(z) \rangle^{d} \det\nolimits_{\Delta} g(z) > 0$. By the inverse function theorem and the first paragraph of the proof, $T$ maps $U$ one-to-one onto $T(U)$, with a continuously differentiable inverse, and the buyers of the products in $T(U)$ are the consumers in $U$. By the change of variables formula, property (ii) holds for these products if and only if $f_\mu(z) = f_\nu(T(z))\, |J_T(z)|$ for almost every $z \in U$, which is \eqref{eq:tightness}.
\end{proof}

In the coordinates of budget shares, equation~\eqref{eq:tightness} becomes the case $t = 1$ of the Monge-Amp\`ere equation of \citet[Theorem~7]{palwong2020} for their cost, with densities relative to the measure $\prod_i s_i^{-1}\, ds_1 \cdots ds_{d-1}$. The factor $\langle z, T(z) \rangle = F(z)/P(T(z))$ in \eqref{eq:tightness} is the value of a unit of her product at her scarcity prices. By \eqref{eq:market-metric}, consumer $z + v$ overspends $v^{\top} g(z)\, v / 2$ on the product of $z$, to second order, so that the consumers around $z$ who overspend at most a given small amount on $T(z)$ form an ellipsoid whose volume is proportional to $(\det\nolimits_{\Delta} g(z))^{-1/2}$. Ceteris paribus, the tighter the product $T(z)$, the smaller the region of consumers around $z$ for whom it is nearly a best product, and the farther apart the products that consumers close to $z$ buy, since $|J_T(z)| = \theta(z)$.

With two goods, the boundary of $K$ is a curve in the plane. The buyers of the products on a short arc of this curve are the consumers whose outer normals $-z/|z|$ lie between the outer normals at the ends of the arc, as for the set $B$ and the consumers $\alpha_K(B)$ in Figure~\ref{fig:cones}(b). The curvature of the curve at a point is the angle by which its normal turns per unit of arc length, the reciprocal of the radius of the circle that fits the curve best \citep[Lemma~2.23 and Remark~2.7]{kuehnel2013}. By \eqref{eq:clearing}, the mass of the consumers whose normals lie between the normals at the ends of the arc equals the supply of the products on the arc. Close consumers thus buy products far apart if the market is tight, that is, if the density of consumers is high relative to that of supply: along a long arc, the normal turns by a small angle, and the curve is flat.

With $d$ goods, the Gauss curvature of the boundary of $K$ at a point is the same ratio with areas: the area of the unit normals at the points of a small piece of the boundary around the point, divided by the area of the piece, in the limit as the piece shrinks to the point \citep[Definition~3.46 and Corollary~4.45]{kuehnel2013}. It is the density, with respect to area, of the integral curvature of \citet{aleksandrov1942}. For $z \in U$, by Section~\ref{sec:duality}, the principal radii of curvature of the boundary of $K$ at $\nabla F(z) = P(T(z))\, T(z)$ are $|z| F(z)$ times the eigenvalues of $g(z)$ on the directions orthogonal to $z$ \citep[Section~2.5]{schneider2014}. The Gauss curvature $\kappa(z)$ at $\nabla F(z)$ is the reciprocal of their product, just as the curvature of a curve is the reciprocal of its radius. Because $g(z)\, z = 0$, the values of $g(z)$ on tangent vectors equal its values on their orthogonal projections onto the directions orthogonal to $z$. The projection maps the vectors $e_i - e_d$, whose Gram determinant is $d$, to vectors whose Gram determinant is $d$ times the squared cosine of the angle between $z$ and $\mathbf 1$, that is, $d \langle z, \mathbf 1 \rangle^2 / (d\, |z|^2) = 1/|z|^2$. The product of the eigenvalues of $g(z)$ on the directions orthogonal to $z$ is therefore $|z|^2 \det\nolimits_{\Delta} g(z)$, so that $\kappa(z) = 1 / \left( |z|^{d+1} F(z)^{d-1} \det\nolimits_{\Delta} g(z) \right)$. With $\langle z, T(z) \rangle = F(z)/P(T(z))$, \eqref{eq:tightness} becomes
\begin{equation}\label{eq:tightness-curvature}
\theta(z) = \frac{F(z)}{P(T(z))^{d}\, |z|^{d+1}\, \kappa(z)}.
\end{equation}
With densities, condition~\eqref{eq:clearing} thus prescribes the Gauss curvature of the boundary of $K$ at every scaled product bought in $U$. Ceteris paribus, the tighter the product $T(z)$, the flatter the boundary of $K$ at its scaled product.

Let the log prices change from $\log P$ to $\log P + \epsilon \ell$, for a continuously differentiable function $\ell$ of the compositions, and let $F_\epsilon$ and $T_\epsilon$ be the unit cost and the allocation at the new prices. Let $\mu(U) = 1$ for a set $U$ as in Proposition~\ref{prop:tightness}, on which $(\epsilon, z) \mapsto F_\epsilon(z)$ is twice continuously differentiable near $\epsilon = 0$. The envelope theorem of \citet[Theorem~1]{milgromsegal2002} states that if the value of an optimization problem and its objective at an optimal choice are differentiable in a parameter, the derivative of the value equals the partial derivative of the objective at that choice. Applied to $\log F_\epsilon(z) = \min_q \left( \log P(q) + \epsilon\, \ell(q) + c(z, q) \right)$, the minimum taken over the products on offer, with the optimal choice $T(z)$ at $\epsilon = 0$, it yields $\partial_\epsilon \log F_\epsilon(z) = \dot\varphi(z)$ at $\epsilon = 0$. Here $\dot\varphi = \ell \circ T$ is the change in the log price of the product of each consumer. Differentiating $T_\epsilon = \nabla F_\epsilon / \langle \nabla F_\epsilon, \mathbf 1 \rangle$ at $\epsilon = 0$, as in the proof of Proposition~\ref{prop:tightness}, yields $\dot T(z) = \langle z, T(z) \rangle \left( \nabla \dot\varphi(z) - T(z) \langle \nabla \dot\varphi(z), \mathbf 1 \rangle \right)$. The gradient $\nabla \dot\varphi(z)$ is orthogonal to $z$, because $\dot\varphi$ is constant along rays. It equals $g(z)\, m(z)$ for the tangent vector $m(z)$ with the coordinates $G(z)^{-1} \nabla_{\Delta} \dot\varphi(z)$, with $\nabla_{\Delta}$ the gradient in the coordinates $z_1, \dots, z_{d-1}$. Hence $\dot T(z) = -DT(z)\, m(z)$. For a continuously differentiable function $\chi$ of the compositions, the derivative of the demand weighted by $\chi$, $\int \chi \circ T_\epsilon\, d\mu$, at $\epsilon = 0$ is therefore
\begin{equation}\label{eq:price-effects}
-\int_U \nabla_{\Delta} (\chi \circ T)^{\top} G^{-1}\, \nabla_{\Delta} (\ell \circ T)\, d\mu.
\end{equation}
This bilinear form in $\chi$ and $\ell$ is symmetric, negative semidefinite, and zero if $\chi$ or $\ell$ is constant. With a continuum of products it plays the role of the Hessian of $\Psi$: the inverse of the market metric, weighted by the population, takes the place of the matrix of price effects. Ceteris paribus, the demand reacts strongly to prices if $g$ is small, that is, if close consumers overspend little on each other's products.

\begin{proposition}\label{prop:statics}
Let $U$ be as in Proposition~\ref{prop:tightness}, connected, with $\mu(U) = 1$ and $f_\mu > 0$ on $U$. Let the population and the supply change along paths with the densities $(1 + \epsilon \xi + o(\epsilon))\, f_\mu$ and $(1 + \epsilon \zeta + o(\epsilon))\, f_\nu$, with $\int \xi\, d\mu = \int \zeta\, d\nu = 0$. Let the equilibrium log prices change as $\log P + \epsilon \dot\ell + o(\epsilon)$, for a continuously differentiable function $\dot\ell$, with unit costs $F_\epsilon$ twice continuously differentiable in $(\epsilon, z)$ near $\epsilon = 0$ on $U$. Then $\dot\varphi = \dot\ell \circ T$ satisfies, for every continuously differentiable function $\chi$ of the compositions and $X = \chi \circ T$,
\begin{equation}\label{eq:statics}
\int_U \nabla_{\Delta} X^{\top} G^{-1}\, \nabla_{\Delta} \dot\varphi\, d\mu = \int_U X\, (\xi - \zeta \circ T)\, d\mu.
\end{equation}
Equation~\eqref{eq:statics} is the weak form, with the natural boundary condition, of
\[
\operatorname{div}(f_\mu\, G^{-1} \nabla_{\Delta} \dot\varphi) = f_\mu\, (\zeta \circ T - \xi) \quad \text{on } U,
\]
with the divergence in the coordinates $z_1, \dots, z_{d-1}$ defined by duality against continuously differentiable functions \citep[Chapter~1, equation~(1.5)]{villani2009}. The function $\dot\varphi$ is unique up to an additive constant, the change of the num\'eraire.
\end{proposition}

\begin{proof}
Let $T_\epsilon$ be the allocation at the prices $P_\epsilon$, and $\mu_\epsilon$ and $\nu_\epsilon$ the population and the supply along the paths. For a continuously differentiable function $\chi$ of the compositions, market clearing states that $\int \chi \circ T_\epsilon\, d\mu_\epsilon = \int \chi\, d\nu_\epsilon$ for every $\epsilon$. At $\epsilon = 0$, the derivative of the right-hand side is $\int \chi\, \zeta\, d\nu = \int_U X\, (\zeta \circ T)\, d\mu$, because $T_{\#} \mu = \nu$. The derivative of the left-hand side is the sum of $\int_U X\, \xi\, d\mu$, the change in the population, and \eqref{eq:price-effects} with $\ell = \dot\ell$, the change in the prices. The derivative of the demand is the weak form of a continuity equation with the velocity field $\dot T$. Equating the two derivatives yields \eqref{eq:statics}. If $\dot\varphi_1$ and $\dot\varphi_2$ satisfy \eqref{eq:statics}, their difference satisfies \eqref{eq:statics} with zero right-hand side, and the choice $X = \dot\varphi_1 - \dot\varphi_2$ yields $\int_U \nabla_{\Delta} (\dot\varphi_1 - \dot\varphi_2)^{\top} G^{-1} \nabla_{\Delta} (\dot\varphi_1 - \dot\varphi_2)\, d\mu = 0$. Since $G^{-1}$ is positive definite and $f_\mu > 0$ on $U$, the continuous integrand vanishes. Hence $\nabla_{\Delta} (\dot\varphi_1 - \dot\varphi_2) = 0$ on $U$, and $\dot\varphi_1 - \dot\varphi_2$ is constant on the connected set $U$.
\end{proof}

If $f_\mu$ and the eigenvalues of $G$ are bounded above and away from zero on $U$, and $U$ is the image of a bounded convex set of budget shares, the bilinear form on the left of \eqref{eq:statics} is bounded. It is coercive on the functions with mean zero, by the Poincar\'e inequality on convex sets \citep[equation~(7.45)]{gilbargtrudinger2001}, applied in the coordinates of budget shares. By the Lax-Milgram theorem \citep[Theorem~5.8]{gilbargtrudinger2001}, for all square-integrable $\xi$ and $\zeta$ with mean zero, \eqref{eq:statics} has a unique solution $\dot\varphi$ with mean zero and finite energy, $\dot\varphi = \Gamma (\xi - \zeta \circ T)$. The Green operator $\Gamma$ is symmetric and positive semidefinite in $L^2(\mu)$, as the bilinear form is.

Taking $X = \dot\varphi$ in \eqref{eq:statics} yields $\int_U \dot\varphi\, (\xi - \zeta \circ T)\, d\mu = \int_U \nabla_{\Delta} \dot\varphi^{\top} G^{-1} \nabla_{\Delta} \dot\varphi\, d\mu \ge 0$. On average over the consumers, the log prices of their products thus change with the sign of the change in excess demand: more consumers of a kind raise the prices of the products they buy, and more supply of a kind of products lowers their prices. The symmetry of $\Gamma$ means that the price changes caused by a change $\xi_1$ in the population, weighted by a second change $\xi_2$, equal the price changes caused by $\xi_2$, weighted by $\xi_1$: $\int_U \Gamma(\xi_1)\, \xi_2\, d\mu = \int_U \xi_1\, \Gamma(\xi_2)\, d\mu$. With finitely many products, the excess demand is $\nabla \Psi(\ell) = D(\ell) - \nu$. By the implicit function theorem, a change $d\nu$ in the supply and a change $dD$ in the demand at fixed prices, coming from the population, change the log prices by $d\ell = (-\nabla^2 \Psi)^{-1} (dD - d\nu)$ on the log prices that sum to zero, if $\nabla^2 \Psi$ has only the constants in its kernel. With a continuum of products, $\Gamma$ takes the place of the inverse of minus the Hessian of $\Psi$, and in both cases the symmetry is the symmetry of the price effects.

%% file: paper_c_sec_v.tex
\section{Supply in units or in value, and CES demand}\label{sec:units}

If each consumer, instead of buying one unit of a product, spends her budget $w$ on the product that she prefers, she obtains $w/P(q)$ units of it, and her ranking of the products follows from the homogeneity of her utility, whereas under unit demand it is an assumption (Section~\ref{sec:market}). Market clearing then accounts in money instead of consumers: the budgets of the buyers of the products in a Borel set $B$ add up to the value of the supply in $B$. With $\bar w(z)$ the mean budget of the consumers with scarcity prices $z$, this condition states that $T_{\#} \mu_w = \nu_v$, for the population weighted by budgets, $\mu_w(dz) \propto \bar w(z)\, \mu(dz)$, and the distribution of the supply in value, $\nu_v(dq) \propto P(q)\, \nu(dq)$. The equilibrium allocation is thus the quantile function of $\nu_v$ relative to $\mu_w$, and both distributions are identified: household surveys record the expenditure in the market together with the budget shares outside it, and sales data record revenues. If the supply is fixed in units, $\nu_v$ depends on the prices, and the market is a Fisher market with linear utilities, in which consumer $z$ derives the utility $\langle z, q \rangle^{-1}$ from a unit of $q$. Its equilibrium allocations maximize total logarithmic utility weighted by budgets \citep[Existence Theorem and p.~168]{eisenberggale1959}, just as the equilibrium allocations under unit demand maximize total logarithmic utility (Section~\ref{sec:duality}).

At given prices, consumers with the same budget shares buy the same product; to let consumers who look alike buy different products, discrete choice models add independent shocks to the utilities of the alternatives, with the Gumbel distribution in the logit model \citep[Lemma~1]{mcfadden1974}. If the logarithm of the utility of every unit of every product has such a shock, $t > 0$ times a standard Gumbel variable (with distribution function $x \mapsto \exp(-e^{-x})$),\footnote{One shock per unit, so that a product in larger supply offers more draws. With one shock \textit{per product}, as in discrete choice models with finitely many products $q_k$, the allocation is the same, and the log price of $q_k$ is $\log P(q_k) - t \log \nu(\{q_k\})$, since $\left( \nu(\{q_k\})^{-t} P(q_k) \langle z, q_k \rangle \right)^{-1/t} = \nu(\{q_k\}) \left( P(q_k) \langle z, q_k \rangle \right)^{-1/t}$.} consumer $z$ buys a product in a Borel set $B$ with probability $\int_B \left( F_t(z) / (P(q) \langle z, q \rangle) \right)^{1/t} d\nu(q)$, with $F_t(z) = \left( \int (P(q) \langle z, q \rangle)^{-1/t}\, d\nu(q) \right)^{-t}$. Since wealth adds $\log w$ to the logarithm of the utility (Section~\ref{sec:market}), the shock multiplies her willingness to pay for the unit by a random factor whose logarithm has standard deviation $\pi t / \sqrt{6}$; in the usual normalization of the logit, with shocks of scale one, the log price has the coefficient $-1/t$. Her unit cost at scale $t$, $F_t(z)$, is the power mean of order $a = -1/t$ of her costs $P(q) \langle z, q \rangle$, and it decreases to her unit cost $F(z)$ as $t \to 0$. Her choice probabilities are the expenditure shares of a CES utility with elasticity of substitution $(1 + t)/t$, in which a unit of $q$ has the quality $\langle z, q \rangle^{-1}$, and $F_t(z)$ is its price index; if she spends her budget on the product that she buys, her expected demand is thus CES demand, as \citet[p.~140, equations~(8) and~(9)]{andersondepalmathisse1987} show for the logit model.

With $\varphi_t = \log F_t$ and $\psi = -\log P$, the choice probabilities form the distribution
\[
\gamma_t(dz, dq) = e^{(\varphi_t(z) + \psi(q) - c(z,q))/t}\, \mu(dz)\, \nu(dq),
\]
whose first marginal is $\mu$, and market clearing at scale $t$ states that its second marginal is $\nu$. If $\int \log \min_i z_i \, d\mu(z) > -\infty$, the cost $c(z,q) - \log \min_i z_i$, which differs from $c$ by a function of $z$, is nonnegative and integrable. By \citet[Theorem~4.2]{nutz2022}, applied to this cost divided by $t$, the minimization of $\int c \, d\gamma + t\, H(\gamma \mid \mu \otimes \nu)$, with $H$ the relative entropy, over the transport plans $\gamma$ from $\mu$ to $\nu$ then has a unique solution, the only transport plan from $\mu$ to $\nu$ with a density of the form of $\gamma_t$, and its potentials are unique up to an additive constant. The equilibrium transport plan is thus the solution of the entropic regularization of the optimal transport problem for the cost $c$: for every supply and every $t > 0$, an equilibrium exists, and its prices are unique up to the num\'eraire for $\nu$-almost every product, without the hypotheses of Propositions~\ref{prop:existence} and~\ref{prop:uniqueness}. \citet[Theorem~3 and Example~4.1]{galichonsalanie2022} obtain this regularization from logit heterogeneity in matching, and \citet[Section~3, Theorem~3]{palwong2020} obtain the optimal transport plan for the cost $c$ as the limit of a multiplicative Schr\"odinger problem. The prices depend on the scale: in the economy of Figure~\ref{fig:cones}(a), at $t = 1$, the prices $1$, $0.8$ and $1$ leave the balanced bundle with buyers of mass $0.167$ instead of $0.2$, and the market clears when its price is $0.637$.

With finitely many products, the market at scale $t$ is a mixed logit model whose mixing distribution is the population, and the step of Sinkhorn's algorithm that clears the market for the products, $\psi \mapsto \psi - t \log D_\psi$ with $D_\psi$ the ratio of demand to supply, is the contraction mapping of \citet[equation~(6.8) and Appendix~I]{berrylevinsohnpakes1995} in the mean utilities $\psi/t$. Let $\mathcal{E}$ take a function of the products to its conditional expectation given the consumer under $\gamma_t$. The measures $e^{(\varphi + \psi - c)/t}\, \mu \otimes \nu$ form an exponential family with the potentials as natural parameters and the marginals as expectation parameters, whose Fisher information has the identity as diagonal blocks and $\mathcal{E}$ and $\mathcal{E}^{\ast}$ as the other blocks \citep[Section~4 and Theorem~5, for finitely many consumers and products]{amarikarakidaoizumi2018}. The matrix of price effects at scale $t$ is $-(\mathrm{id} - \mathcal{E}^{\ast} \mathcal{E})/t$, and $\mathrm{id} - \mathcal{E}^{\ast} \mathcal{E}$ is the Schur complement of this information on the products, the information on the potentials of the products when those of the consumers are unknown. If $c$ is bounded on the support of $\gamma_t$, a change $\xi$ of the population and $\zeta$ of the supply, as in Proposition~\ref{prop:statics}, changes the expected log price of the product of a consumer by $\Gamma_t(\xi - \mathcal{E}\zeta)$, with $\Gamma_t = t\, \mathcal{E} \mathcal{E}^{\ast} (\mathrm{id} - \mathcal{E} \mathcal{E}^{\ast})^{-1}$ symmetric and positive semidefinite, which plays the role of the Green operator $\Gamma$ of that proposition.

%% file: paper_c_sec_vi.tex
\section{Equilibrium with a continuum of goods}\label{sec:continuum}

\citet[Section~2.1]{mascolell1975} describes a unit of a commodity by its characteristics, a point of a compact metric space. In the market of this paper, the characteristics of a product are its composition: a point of $\overline{\Delta}^{d-1}$ with $d$ goods, and a function with a continuum of goods. Let the goods be indexed by $i \in [0,1]$ and measured in their normalized units (Section~\ref{sec:market}), and let a consumer spend the fraction $\int_A s(i)\, di$ of her budget on the goods in a Borel set $A \subset [0,1]$, with $s$ the density of her budget shares. For a bundle with $\int_A x(i)\, di$ normalized units of the goods in each such set, the symmetric Cobb-Douglas utility of Section~\ref{sec:market} becomes $\exp ( \int_0^1 \log x(i)\, di )$, which, for a budget $w$ at the prices $z$, is maximized by $x(i) = w / z(i)$: a consumer with this utility spends the same amount on sets of goods of the \textit{same length}. Lebesgue measure thus determines which sets of goods count equally, and the Cobb-Douglas consumer buys the composition $s$ at the scarcity prices $z(i) = s(i)^{-1} / \int_0^1 s(j)^{-1}\, dj$ of the consumer $s$. A product is a density $q \ge 0$ with $\int_0^1 q(i)\, di = 1$, and its value at her scarcity prices is $\langle z, q \rangle = \int_0^1 z(i)\, q(i)\, di$, with the cost $c(z,q) = \log \langle z, q \rangle$. With $d$ goods and sums in the place of the integrals, the market is that of Sections~\ref{sec:market} to~\ref{sec:units}. Since the market depends on the goods only through integrals, $[0,1]$ with Lebesgue measure represents every set of goods with a countably generated $\sigma$-algebra and an atomless probability measure, by the isomorphism theorem for measure algebras.

The value of every product at the scarcity prices of consumer $z$ is finite if and only if $z$ is bounded. The infimum of $\langle z, q \rangle$ over the products $q$ is the essential infimum of $z$, the counterpart of the bound $\langle z, q \rangle \ge \min_i z_i$ of Section~\ref{sec:duality}, so that the values of all products are bounded away from zero if and only if $z$ is. Let the population be concentrated on the set $Z_\eta = \{ z \in L^\infty[0,1] : \eta \le z \le \eta^{-1},\ \int_0^1 z(i)\, di = 1 \}$ for some $\eta \in (0,1)$. The consumers in $Z_\eta$ have bounded budget shares: for $z \in Z_\eta$, the density of her budget shares lies between $\eta^2$ and $\eta^{-2}$, and a density between $\eta$ and $\eta^{-1}$ yields scarcity prices in $Z_{\eta^2}$. The scarcity price $z(i)$ is also the marginal rate of substitution between good $i$ and the balanced bundle $\mathbf 1$ of the Cobb-Douglas utility at her composition $s$, and the upper bound on $z$ is one of the ``a priori bounds on the marginal rates of substitution'' with respect to a composite bundle by which \citet[p.~1043]{mascolell1986} introduces properness. Since $z$ supports the preferred set of this utility at $s$, and $|\langle z, y \rangle| < \eta^{-1} \eta = \langle z, \mathbf 1 \rangle$ if $\|y\|_1 < \eta$, the utility is proper at $s$ in his sense, with the bundle $\mathbf 1$ and the ball of radius $\eta$ in $L^1[0,1]$, the same for all consumers in $Z_\eta$.

On $Z_\eta$, every value $\langle z, q \rangle$ lies between $\eta$ and $\eta^{-1}$, so that the cost is bounded, $|c(z,q)| \le \log(1/\eta)$, whereas the cost of Section~\ref{sec:clearing} is unbounded near the vertices of $\Delta^{d-1}$. The cost is also continuous when products converge in $L^1[0,1]$ and consumers in the weak* topology, in which $z_n$ converges to $z$ if the value $\langle z_n, q \rangle$ of every product converges to $\langle z, q \rangle$, since $|\langle z', q' \rangle - \langle z, q \rangle| \le \eta^{-1} \|q' - q\|_1 + |\langle z' - z, q \rangle|$. For this topology, $Z_\eta$, a closed and bounded subset of the dual $L^\infty[0,1]$ of the separable space $L^1[0,1]$, is compact and metrizable by the Banach-Alaoglu theorem, and the set $\overline{\Delta}^{\infty}$ of products is closed in $L^1[0,1]$. Populations and supplies are thus distributions on complete separable metric spaces, with a bounded and continuous cost, the setting of Kantorovich duality \citep[Theorem~5.10]{villani2009}.

Kantorovich duality yields an optimal transport plan between the population and the supply, and this plan is an equilibrium in the sense of Section~\ref{sec:market} only if it is concentrated on the graph of a transport map. With a continuum of goods, the allocation is in general a transport plan: a consumer may have several best products, and consumers with the same scarcity prices may buy different ones, whereas under the conditions of Proposition~\ref{prop:existence} almost every consumer has at most one best product and the allocation is a transport map. \citet[Section~4]{harthildenbrandkohlberg1974} describe an allocation by its distribution on the commodity space, and the equilibria of \citet[Section~2.9]{mascolell1975} are joint distributions of the characteristics of the agents and of their consumption. An equilibrium is then a pair $(\psi, \gamma)$ of a price system $\psi : \operatorname{supp} \nu \to \R$ and a distribution $\gamma$ of pairs $(z, q)$ of a consumer and a product such that (i) for $\gamma$-almost every pair, the product $q$ minimizes $c(z, \cdot) - \psi$ over $\operatorname{supp} \nu$, and (ii) $\gamma$ is a transport plan from $\mu$ to $\nu$, that is, its marginals are $\mu$ and $\nu$: the consumers who buy products in a Borel set $B$ have the mass $\nu(B)$ of the supply in $B$. If $\gamma$ is concentrated on the graph of such a map $T$, the distribution of $(z, T(z))$ for $z$ drawn from $\mu$, conditions (i) and (ii) are those of Section~\ref{sec:market}.

\begin{theorem}\label{thm:continuum}
Let $\eta \in (0,1)$, let the population $\mu$ be a Borel probability measure on $Z_\eta$, and let the supply $\nu$ be a Borel probability measure on $\overline{\Delta}^{\infty}$.
\begin{enumerate}[label=(\alph*)]
\item An equilibrium $(\psi, \gamma)$ exists in which $\psi$ is Lipschitz continuous with respect to the norm of $L^1[0,1]$.
\item If $\operatorname{supp} \nu$ is compact in $L^1[0,1]$ and $\operatorname{supp} \mu$ is convex, the prices of two equilibria differ by a constant factor, a change of the num\'eraire, for $\nu$-almost every product.
\item Let $h_1, h_2, \dots \in L^\infty[0,1]$ satisfy $\int_0^1 h_n(i)\, di = 0$, let the constants be the only functions $y \in L^1[0,1]$ with $\langle h_n, y \rangle = 0$ for every $n$, and for every $n$ let the conditional distributions of $\mu$ on the lines $\{ z + s h_n : s \in \R \}$ have densities with respect to Lebesgue measure. Then, at the prices of every equilibrium, almost every consumer has at most one best product, the transport plan $\gamma$ is concentrated on the graph of a transport map $T$, the quantile function of $\nu$ relative to $\mu$, and two equilibria have the same transport map up to a set of consumers of mass zero.
\end{enumerate}
\end{theorem}

Part (a) of Theorem~\ref{thm:continuum} follows from Kantorovich duality, which yields an optimal transport plan $\gamma$ and potentials $\varphi$ and $\psi = \varphi^c$ such that, for $\gamma$-almost every pair $(z, q)$, the product $q$ minimizes $c(z, \cdot) - \psi$ (Section~\ref{sec:duality}; the proofs are in Appendix~\ref{app:proofs}). Since $|c(z,q) - c(z,q')| \le \eta^{-2} \|q - q'\|_1$ for $z \in Z_\eta$, the infimum $\psi = \varphi^c$ is Lipschitz continuous with the constant $\eta^{-2}$: similar products have similar log prices, a property that \citet[Section~2.8]{mascolell1975} imposes on a price system. For (b), the comparison of cost-of-living indices in the proof of Proposition~\ref{prop:uniqueness} holds in any dimension and shows that the transport plan of one equilibrium consists of best choices at the prices of the other. The second part of that proof uses differentiability almost everywhere with respect to Lebesgue measure. Along a segment in $\operatorname{supp} \mu$, a concave unit cost is differentiable except at countably many points, which suffices for the cost-of-living index $r = F_2/F_1$ to be constant on the segment, and the compactness of $\operatorname{supp} \nu$, the counterpart of the compact space of characteristics of Mas-Colell, provides limits of scaled products. For (c), the same fact along the lines parallel to $h_n$ makes the unit cost differentiable in every direction $h_n$ at almost every consumer, and these derivatives determine her scaled product. With finitely many goods, Lemma~\ref{lem:connected} extends Proposition~\ref{prop:uniqueness} to a population whose support is the closure of a connected open set.

\begin{figure}[htbp]
\centering
\includegraphics[width=\textwidth]{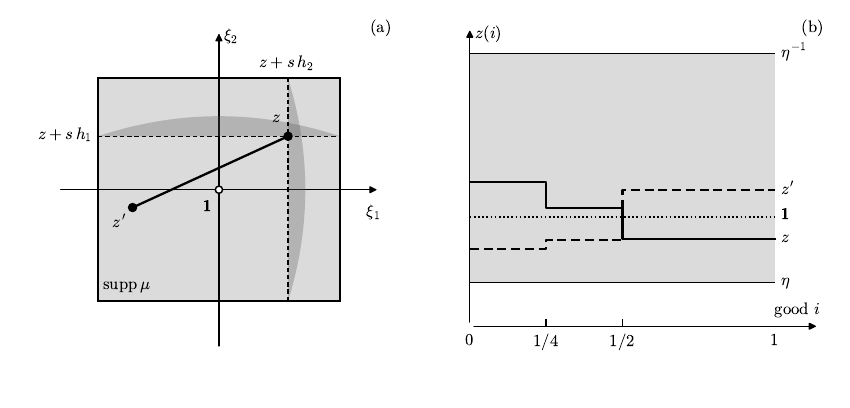}
\caption{The population of the example with two Haar directions: (a) the coefficients $(\xi_1, \xi_2)$, with the convex support of the population, the lines through a consumer $z$ along $h_1$ and $h_2$ with the conditional densities on them, and the segment to a second consumer $z'$; (b) the scarcity prices of $z$ and $z'$ as functions of the good $i$, between the bounds $\eta$ and $\eta^{-1}$, with those of the consumer $\mathbf 1$ dotted.}
\label{fig:continuum}
\end{figure}

Theorem~\ref{thm:continuum} applies, for instance, to a population whose scarcity prices are $z = \mathbf 1 + \sum_{n \ge 1} \xi_n h_n$, with $h_1, h_2, \dots$ the Haar functions on $[0,1]$ other than the constant, each of which is positive on one half of a dyadic interval and negative on the other, and with independent coefficients $\xi_n$ that have positive densities on intervals $[-a_n, a_n]$ such that $\sum_n a_n \|h_n\|_\infty \le 1 - \eta$ (Figure~\ref{fig:continuum}, with two of the functions $h_n$). The scarcity prices of a consumer then differ from those of the consumer $\mathbf 1$ with equal scarcity prices by independent shifts between the two halves of every dyadic interval of goods. Since $\eta \le z \le 2 - \eta \le \eta^{-1}$ and $\int_0^1 z(i)\, di = 1$, the population is concentrated on $Z_\eta$. Appendix~\ref{app:proofs} verifies the hypotheses of Theorem~\ref{thm:continuum}(b) and~(c) on the population. At a positive scale $t$, the bounds of $Z_\eta$ are the only hypothesis: since the cost is bounded, the theorem of \citet[Theorem~4.2]{nutz2022} yields, as in Section~\ref{sec:units}, an equilibrium for every population on $Z_\eta$ and every supply, with prices unique up to the num\'eraire for $\nu$-almost every product.

%% file: paper_c_sec_vii.tex
\section{Identification and counterfactuals}\label{sec:quantile}

Household surveys record the budget shares $s$ outside the market under study, and since budget shares do not depend on wealth (Section~\ref{sec:market}), the distribution of the recorded shares identifies the population $\mu$, the distribution of $\iota(s)$. Sales data on the units sold of each product identify the supply $\nu$, because the market clears; with supply in value, the expenditure of households in the market and the revenues of the products identify $\mu_w$ and $\nu_v$ (Section~\ref{sec:units}). Sales data also contain prices, and a survey of all the spending of a household records the product that it buys together with its budget shares outside the market. The price system and the allocation, which the model determines from $\mu$ and $\nu$, are thus identified if the equilibrium of $(\mu, \nu)$ is unique (prices up to the num\'eraire).

\begin{proposition}\label{prop:identification}
In each of the following cases, the equilibrium prices of $\nu$-almost every product are identified up to the num\'eraire, and the equilibrium allocation is identified, as a transport map up to a set of consumers of mass zero or, in case~(c), as the transport plan $\gamma_t$.
\begin{enumerate}[label=(\alph*)]
\item There are $d$ goods, $\mu(A) = 0$ for every Borel set $A \subset \Delta^{d-1}$ of Hausdorff dimension at most $d-2$, and the support of $\mu$ is the closure of a connected open subset of $\Delta^{d-1}$ (for instance, if $\mu$ has a density with a convex support).
\item There is a continuum of goods, and $\mu$ and $\nu$ satisfy the hypotheses of Theorem~\ref{thm:continuum}(b) and~(c).
\item The shocks have a scale $t > 0$ (Section~\ref{sec:units}), and either there are $d$ goods and $\int \log \min_i z_i \, d\mu(z) > -\infty$, or there is a continuum of goods and $\mu$ is concentrated on $Z_\eta$.
\end{enumerate}
\end{proposition}

\begin{proof}
Since $\mu$ and $\nu$ are identified, it suffices that two equilibria of $(\mu, \nu)$ have the same prices and allocation. In case~(a), Lemma~\ref{lem:connected} yields the conclusions of Proposition~\ref{prop:uniqueness}, and by the last of them, since $\mu$-almost every consumer has at most one best product (Section~\ref{sec:clearing}), the allocations of the two equilibria agree $\mu$-almost everywhere. Case~(b) is Theorem~\ref{thm:continuum}(b) and~(c). Case~(c) is the uniqueness of the entropic transport plan and of its potentials up to an additive constant \citep[Theorem~4.2]{nutz2022}, shown in Sections~\ref{sec:units} and~\ref{sec:continuum}.
\end{proof}

By Proposition~\ref{prop:identification}, the distribution of the pairs $(z, T(z))$, for $z$ drawn from $\mu$, is identified from $\mu$ and $\nu$, which are recorded separately: which consumers buy which products is identified without data that match households to their purchases. The quantile regions $T(B_r)$ of Section~\ref{sec:intro}, the products bought by the consumers $z$ with $\rho(z) \le r$, are identified as well, and their masses $\mu(B_r)$ depend only on the population. Since $\rho(z)$ is large if one of the budget shares of consumer $z$ is small (Section~\ref{sec:intro}), the regions order the products from those bought by consumers who spread their budgets evenly over the goods to those bought by consumers who spend little on some of them.

\begin{figure}[htbp]
\centering
\includegraphics[width=\textwidth]{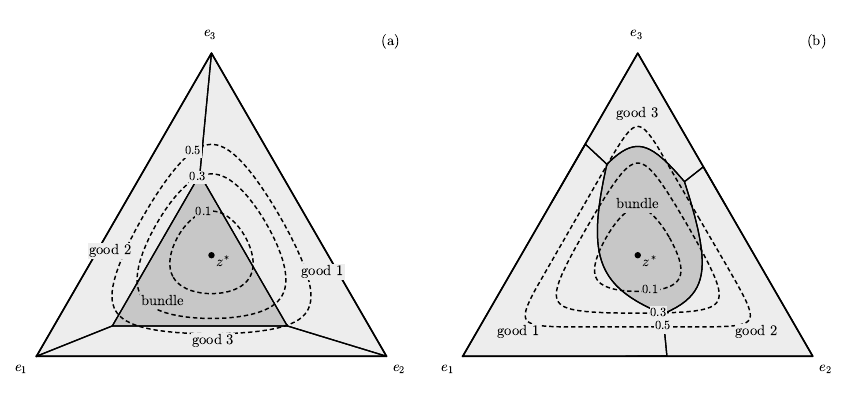}
\caption{Three goods, the uniform population and four products, the single goods $1$, $2$ and $3$ and the balanced bundle, at their equilibrium prices: the cells of the buyers of the products (gray) and the balls $B_r$ of masses $0.1$, $0.3$ and $0.5$ around $z^{\ast}$ (dashed), (a) in scarcity prices $z$ and (b) in budget shares $s = \iota(z)$.}
\label{fig:cells}
\end{figure}

Figure~\ref{fig:cells} shows a market with three goods and the uniform population, the population of the logit model (Section~\ref{sec:market}), in which four products are offered: the single goods $1$, $2$ and $3$, with supplies $0.35$, $0.25$ and $0.15$, and the balanced bundle, with supply $0.25$. The market clears at the prices $1$, $1.4$, $7/3$ and $0.7$, and the central consumer $z^{\ast}$ buys the bundle, the cheapest product. In budget shares (Figure~\ref{fig:cells}(b)), the buyers of a single good are the consumers who spend much on it, and the buyers of the bundle are those whose shares are close to equal. A product belongs to the region $T(B_r)$ if $B_r$ intersects the cell of its buyers in a set of positive mass, and good~$1$ belongs to the regions of mass at least $0.06$, good~$2$ to those of mass at least $0.18$ and good~$3$ to those of mass at least $0.39$. The products are thus added to the regions in the order of their prices, one for each ball in the figure, and the $39$ percent of consumers whose budget shares are least dispersed do not buy the most expensive good.

\begin{figure}[htbp]
\centering
\includegraphics[width=\textwidth]{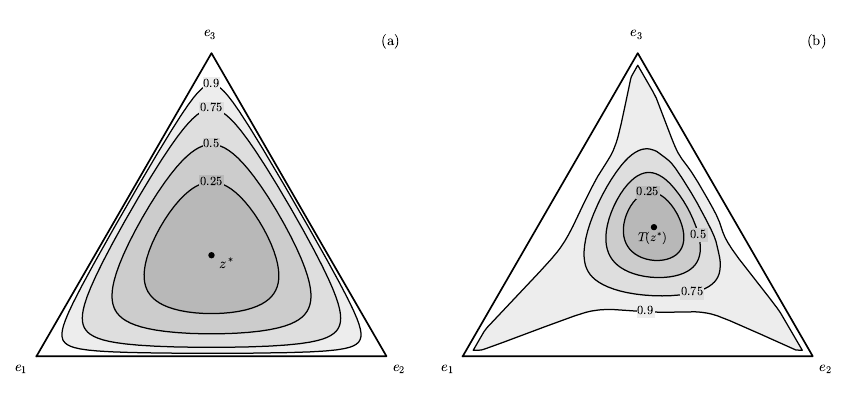}
\caption{Quantile contours with three goods, the uniform population and a supply with the Dirichlet distribution of parameters $3$, $4$ and $5$: (a) the spheres $\{ \rho = r \}$ of masses $0.25$, $0.5$, $0.75$ and $0.9$ around the consumer $z^{\ast}$ with equal budget shares, in scarcity prices; (b) their images under the quantile function $T$, the quantile contours around the product $T(z^{\ast})$ of $z^{\ast}$.}
\label{fig:regions}
\end{figure}

With a continuum of products, the contours $T(\{ \rho = r \})$ are curves. Figure~\ref{fig:regions} shows them for the same population and a supply whose compositions have the Dirichlet distribution with parameters $3$, $4$ and $5$, with the quantile function computed numerically as the expected product of each consumer at the small scale $t = 0.004$ of Section~\ref{sec:units}. The quantile function maps the spheres $\{ \rho = r \}$ of masses $0.25$, $0.5$, $0.75$ and $0.9$ onto contours nested around the product $T(z^{\ast})$ of the central consumer, with the composition $(0.24, 0.33, 0.43)$. Since $T_{\#} \mu = \nu$, the region inside the contour of mass $\tau$ contains the fraction $\tau$ of the supply. The outer contour reaches toward the corners of the simplex, where the products are rich in one good and, as in Figure~\ref{fig:cells}, are bought by the consumers who spend most of their budget on that good.

Since the population and the supply identify the prices, the model is overidentified if prices are recorded: at these prices, the consumers whose best products lie in a Borel set $B$ must have the mass $\nu(B)$, and every purchase that a survey records together with the budget shares of the household must have the market divergence $D(z,q) = 0$. If each product $q$ has, in addition, a quality $e^{\omega(q)}$ that all consumers value and that the data do not record (the counterpart of the unobserved product characteristic of \citealp[pp.~245-246]{berry1994}), consumer $z$ derives the utility $e^{\omega(q)} / \langle z, q \rangle$ from a unit of $q$, and $\mu$ and $\nu$ identify the quality-adjusted prices $P e^{-\omega}$ in the place of the prices. The recorded prices then identify the quality of each product up to a constant, by the inversion of market shares of \citet[p.~249]{berry1994} with the distribution of the consumers identified and the coefficient of the log price known, so that the instruments that his equation~(12) requires for the price are not needed.\footnote{In his equation~(12), $\delta_j = x_j \beta - \alpha p_j + \xi_j$, the mean utilities $\delta_j$ obtained from the market shares require instruments for the price, because $\alpha$ is unknown and $p_j$ is correlated with $\xi_j$; here the mean utility of $q$ is $\omega(q) - \log P(q)$, with the coefficient of the log price fixed by the model.} The allocation is still identified, and the recorded purchases test the model by the condition of Proposition~\ref{prop:rationalization}, which does not involve prices.

\begin{proposition}\label{prop:rationalization}
Let $\mathcal{R} \subset \Delta^{d-1} \times \overline{\Delta}^{d-1}$ be a finite set of recorded purchases $(z, q)$. There are prices $P(q) > 0$ of the compositions $q$ bought in $\mathcal{R}$ at which, for every $(z, q) \in \mathcal{R}$, the product $q$ is a best product for $z$ among these compositions, if and only if
\begin{equation}\label{eq:cyclical}
\prod_{i=1}^{m} \frac{\langle z_i, q_{i+1} \rangle}{\langle z_i, q_i \rangle} \ge 1 \quad \text{for all } (z_1, q_1), \dots, (z_m, q_m) \in \mathcal{R}, \text{ with } q_{m+1} = q_1.
\end{equation}
\end{proposition}

\begin{proof}
If such prices exist, then $P(q_i) \langle z_i, q_i \rangle \le P(q_{i+1}) \langle z_i, q_{i+1} \rangle$ for every $i$, and the product of these inequalities, in which the prices cancel, is \eqref{eq:cyclical}. Conversely, fix a composition $q_0$ bought in $\mathcal{R}$, and let $\psi(q')$ be the minimum of $\sum_{i=1}^{m} \left( c(z_i, q_{i+1}) - c(z_i, q_i) \right)$ over $(z_1, q_1), \dots, (z_m, q_m) \in \mathcal{R}$ with $q_1 = q_0$ and $q_{m+1} = q'$. By \eqref{eq:cyclical}, deleting the pairs between two equal compositions does not increase the sum, so that the minimum is taken over finitely many sequences. For $(z, q) \in \mathcal{R}$ and a composition $q'$ bought in $\mathcal{R}$, appending $(z, q)$ to a sequence that attains $\psi(q)$ yields $\psi(q') \le \psi(q) + c(z, q') - c(z, q)$, so that $q$ is a best product for $z$ at the prices $e^{-\psi}$. The construction is that of the proof of Theorem~2 of \citet[p.~103]{varian1983}, with the scarcity prices in the place of prices.
\end{proof}

If every product contains every good, $\langle z_i, q_{i+1} \rangle / \langle z_i, q_i \rangle$ is the mean of the ratios $q_{i+1,k} / q_{i,k}$ of the contents of the goods, weighted by their shares in the value of $q_i$ at the scarcity prices $z_i$, and \eqref{eq:cyclical} is the multiplicative cyclical monotonicity of \citet[Definition~2]{palwong2016}, with the compositions bought in the place of market weights and the value shares in the place of portfolio weights. With the scarcity prices in the place of prices and the products in the place of bundles, \eqref{eq:cyclical} is the homothetic axiom of revealed preference of \citet[Theorem~2, p.~103]{varian1983}. If the scarcity prices of each buyer are divided by the value $\langle z, q \rangle$ of her purchase, as he divides prices by expenditure, the reciprocal prices $1/P(q)$ are the numbers of his condition~(3), and his utility function, equation~(19) on p.~104, becomes $u_{\mathcal{R}}(x) = \min_{(z, q) \in \mathcal{R}} \langle z, x \rangle / (P(q) \langle z, q \rangle)$. It equals $1/P(q)$ at every composition $q$ bought, and $u_{\mathcal{R}}(x) \le 1/P(q)$ if $\langle z, x \rangle \le \langle z, q \rangle$ for $(z, q) \in \mathcal{R}$, so that it rationalizes the purchases. On the compositions, $u_{\mathcal{R}}$ is the reciprocal of the hedonic price of Section~\ref{sec:duality}, taken over the recorded consumers. In Varian's test, the scarcity prices of the buyers are thus the prices, and the reciprocal prices of the products are the utility levels.

By Proposition~\ref{prop:identification}, a counterfactual pair $(\mu', \nu')$, after a change of the population or the supply, identifies its prices and its allocation $T'$ as well, if it satisfies one of the conditions there and has an equilibrium (Proposition~\ref{prop:existence}, Theorem~\ref{thm:continuum}(a) and Section~\ref{sec:units}), provided that the change does not alter the characteristics of the consumers. A consumer then has the same scarcity prices $z$ in both markets, her rank in the quantile function, so that $T(z)$ and $T'(z)$ are her products before and after the change, and the rank invariance that \citet[p.~248, Assumption~A4(a)]{chernozhukovhansen2005} assume holds here by construction. Her cost-of-living index between the markets before and after the change, $F'(z)/F(z)$, the factor by which the cost of a unit of utility changes for her (Section~\ref{sec:clearing}), is identified up to a factor common to all consumers, which compares the effect of the change across consumers. For small changes, the log price of the product of each consumer changes by $\Gamma(\xi - \zeta \circ T)$ (Proposition~\ref{prop:statics}), with the Green operator $\Gamma$ determined by $\mu$ and the prices, and $\Gamma_t$ takes its place at a scale $t > 0$ (Section~\ref{sec:units}). With finitely many products, the matrix of price effects, the Hessian matrix of $\Psi$ (Section~\ref{sec:clearing}), is identified from $\mu$ and the prices, without any variation of the prices.

%% file: paper_c_sec_viii.tex
\section{Limits and extensions}\label{sec:limits}

If a unit of utility derived from $q$ costs consumer $z$ the amount $P(q)\, e^{\tilde c(z,q)}$, with a function $\tilde c : \Delta^{d-1} \times \overline{\Delta}^{d-1} \to \R$ in the place of the cost $c$, the equilibrium allocation is the quantile function of $\nu$ relative to $\mu$ for the cost $\tilde c$. The set $K$, Shephard's duality (Section~\ref{sec:duality}) and the curvature equation~\eqref{eq:tightness-curvature}, in contrast, use that $e^{c(z,q)} = \langle z, q \rangle$ is the value of $q$ at her scarcity prices. For both costs, $c$ and $\tilde c$, her choice does not depend on her wealth. If wealth affects what she chooses, the matrix of price effects contains income effects in addition to the substitution effects of Section~\ref{sec:clearing}, and income effects are in general not symmetric. For an optimal transport problem with the price system as its potential, the excess demand is the gradient of the dual objective, as $D - \nu = \nabla \Psi$ in Section~\ref{sec:clearing}, and the matrix of price effects is the Hessian matrix of this objective, which is symmetric. With income effects, the equilibrium allocation is therefore in general not an optimal transport map whose potential is the price system.

With budgets fixed in money and supply fixed in units, the market of Section~\ref{sec:units} is a Fisher market, an exchange economy whose consumers are endowed only with money, and its equilibrium allocations still maximize a concave function, the total logarithmic utility weighted by budgets. In the exchange economy of \citet{mascolell1975}, the budgets are the values of endowments at the prices, and his Theorem~1 answers the question of existence. The theorem of Sonnenschein, Mantel and Debreu shows that in exchange economies, the excess demand on prices bounded away from zero is restricted only by continuity, homogeneity and Walras' law, so that it is in general not a gradient. If the budgets in the market of this paper are values of endowments, the weights $\bar w(z)$ of the population in the clearing condition $T_{\#} \mu_w = \nu_v$ depend on the prices, and with them the reference distribution of the quantile function. The market of this paper, like the quasilinear theory of Section~\ref{sec:intro}, is thus a general-equilibrium theory of the integrable part, whose excess demand is the gradient of a concave function.

Proposition~\ref{prop:existence} does not cover a continuum of products that charges the boundary of the simplex, that is, of products that lack some goods, and \citet[Section~1, after Theorem~1]{schneider2024} states the extension of his Theorem~1 to such a supply as an open question. Prices need not be finite there: in the benchmark economy of Section~\ref{sec:duality}, the willingness to pay $F_0(z) / \langle z, q \rangle$ for a composition $q$ that lacks good $i$ is unbounded, and the hedonic price of $q$ is infinite. Along the segment from $z^{\ast}$ to the vertex $e_i$, the value $\langle z, q \rangle$ is of the order of the distance from $e_i$, and $F_0(z) = d\, \mathrm{GM}(z)$ of the order of this distance to the power $(d-1)/d$. At a positive scale, every supply has an equilibrium if $\int \log \min_i z_i \, d\mu(z) > -\infty$ (Section~\ref{sec:units}); with a continuum of goods, every supply on $\overline{\Delta}^{\infty}$ has one if the population is concentrated on $Z_\eta$ (Theorem~\ref{thm:continuum}(a)); and the uniqueness of Proposition~\ref{prop:uniqueness} holds for every supply.

%% file: paper_c_app_a.tex
\begin{appendices}

\section{Proofs}\label{app:proofs}

\begin{proof}[Proof of Theorem~\ref{thm:continuum}(a)]
With the weak* topology, $Z_\eta$ is compact and metrizable, $\overline{\Delta}^{\infty}$ is a closed subset of the separable Banach space $L^1[0,1]$, and the cost $c$ is continuous on $Z_\eta \times \overline{\Delta}^{\infty}$, with $|c| \le \log(1/\eta)$ (Section~\ref{sec:continuum}). By the Kantorovich duality theorem \citep[Theorem~5.10(iii)]{villani2009}, there are an optimal transport plan $\gamma$ from $\mu$ to $\nu$ and a function $\varphi : Z_\eta \to \R \cup \{-\infty\}$ such that $\psi = \varphi^c$, that is, $\psi(q) = \inf_z \left( c(z,q) - \varphi(z) \right)$, satisfies $\varphi(z) + \psi(q) = c(z,q)$ for $\gamma$-almost every pair $(z, q)$ (in the notation of Villani, the function $-\varphi$ is $c$-convex and $\psi$ is its $c$-transform). By the definition of $\psi$, $\varphi(z) + \psi(q) \le c(z,q)$ for all pairs, and since $\psi(q_0)$ is finite for some $q_0$, the function $\varphi$ is bounded above by $\log(1/\eta) - \psi(q_0)$, so that $\psi$ is real-valued.

Since $|\log a - \log b| \le |a - b| / \min(a, b)$ for $a, b > 0$, and since $\langle z, q \rangle \ge \eta$ and $|\langle z, q - q' \rangle| \le \eta^{-1} \|q - q'\|_1$ for $z \in Z_\eta$, the inequality $|c(z,q) - c(z,q')| \le \eta^{-2} \|q - q'\|_1$ holds for all products, and $\psi$, an infimum of functions of $q$ with this Lipschitz constant, is Lipschitz with the constant $\eta^{-2}$. For $\gamma$-almost every pair $(z, q)$, the product $q$ belongs to $\operatorname{supp} \nu$ and $c(z,q') - \psi(q') \ge \varphi(z) = c(z,q) - \psi(q)$ for every product $q'$, so that $q$ minimizes $c(z, \cdot) - \psi$ over $\operatorname{supp} \nu$, which is condition (i) for the restriction of $\psi$ to $\operatorname{supp} \nu$. Condition (ii) holds because the marginals of $\gamma$ are $\mu$ and $\nu$.
\end{proof}

\begin{proof}[Proof of Theorem~\ref{thm:continuum}(b)]
Let $(\psi_1, \gamma_1)$ and $(\psi_2, \gamma_2)$ be equilibria, with the prices $P_i = e^{-\psi_i}$ and the unit costs $F_i(z) = \inf_{q \in \operatorname{supp} \nu} P_i(q) \langle z, q \rangle$, which are positive because the prices of an equilibrium are bounded away from zero (Section~\ref{sec:duality}). With $\varphi_i = \log F_i$, the function $\tilde\psi_i(q) = \inf_{z \in \operatorname{supp} \mu} \left( c(z,q) - \varphi_i(z) \right)$ satisfies $\tilde\psi_i \ge \psi_i$, with equality at every product that a consumer in $\operatorname{supp} \mu$ buys, and $\tilde\psi_i(q) \le c(z,q) - \varphi_i(z)$ for $z \in \operatorname{supp} \mu$. Hence the prices $e^{-\tilde\psi_i}$ have the unit costs $F_i$ on $\operatorname{supp} \mu$, $(\tilde\psi_i, \gamma_i)$ is an equilibrium, and $\tilde\psi_i = \psi_i$ for $\nu$-almost every product. As in the proof of part (a), $\tilde\psi_i$ is Lipschitz continuous, so that, $\operatorname{supp} \nu$ being compact, the infimum that defines $F_i(z)$ is attained and $F_i$ is continuous on $\operatorname{supp} \mu$ in the weak* topology. Replacing $\psi_i$ by $\tilde\psi_i$, let the price systems be Lipschitz continuous.

Let $r = F_2 / F_1$. If $q$ is a best product for $z$ at the prices $P_1$ and for $y$ at the prices $P_2$, the first part of the proof of Proposition~\ref{prop:uniqueness} shows that $r(z) \le r(y)$, with equality only if $q$ is a best product for $z$ at the prices $P_2$ as well, and then $P_2(q) / P_1(q) = r(z)$. As in that proof, draw a product $q$ from $\nu$, and then $z$ and $y$ from the conditional distributions of the buyers of $q$ under $\gamma_1$ and under $\gamma_2$. Both $z$ and $y$ have the distribution $\mu$, and $r(z) \le r(y)$, so that $r(z) = r(y)$ almost surely, because the bounded function $\arctan r$ has the same expectation at $z$ and at $y$. Hence, for $\gamma_1$-almost every pair $(z, q)$, the product $q$ is a best product for $z$ at both price systems, and $P_2(q) / P_1(q) = r(z)$.

Every consumer $x \in \operatorname{supp} \mu$ has a product $q$ that is best for her at both price systems, with $P_2(q) / P_1(q) = r(x)$. Every weak* open neighborhood $U$ of $x$ satisfies $\gamma_1(U \times \operatorname{supp} \nu) = \mu(U) > 0$, so there are pairs $(z_n, q_n)$ as in the previous paragraph such that $z_n$ converges to $x$ in the weak* topology, which is metrizable on $Z_\eta$. Since $\operatorname{supp} \nu$ is compact, a subsequence of $(q_n)$ converges in $L^1[0,1]$ to some $q \in \operatorname{supp} \nu$, and the continuity of $P_1$, $P_2$, $F_1$, $F_2$ and of $(z, q) \mapsto \langle z, q \rangle$ (Section~\ref{sec:continuum}) yields $P_i(q) \langle x, q \rangle = F_i(x)$ for $i = 1, 2$ and $P_2(q) / P_1(q) = r(x)$.

Let $x_0, x_1 \in \operatorname{supp} \mu$ and $x_s = (1 - s) x_0 + s x_1$, which belongs to $\operatorname{supp} \mu$ for $s \in [0,1]$ because the support is convex. The functions $s \mapsto F_i(x_s)$ are positive and concave, as infima of affine functions of $s$, so $s \mapsto \log F_i(x_s)$ is concave, locally Lipschitz on $(0,1)$ \citep[Theorem~10.4]{rockafellar1970} and differentiable except at countably many points. At a point $s$ at which both are differentiable, let $q$ be a product as in the previous paragraph for $x = x_s$. The affine functions $s' \mapsto P_i(q) \langle x_{s'}, q \rangle$ are at least $F_i(x_{s'})$ and equal to it at $s$, so that $\frac{d}{ds} F_i(x_s) = P_i(q) \langle x_1 - x_0, q \rangle$, and since $P_2(q) = r(x_s) P_1(q)$ and $F_2(x_s) = r(x_s) F_1(x_s)$, the derivatives of $\log F_1(x_s)$ and $\log F_2(x_s)$ are equal. The continuous function $s \mapsto \log r(x_s)$ is thus locally Lipschitz on $(0,1)$ with derivative zero almost everywhere, hence constant on $[0,1]$. Since $\operatorname{supp} \mu$ is convex, $r$ is constant on it, $r = k$, and $P_2(q) = k P_1(q)$ for $\gamma_1$-almost every pair $(z, q)$, that is, for $\nu$-almost every product $q$.
\end{proof}

\begin{proof}[Proof of Theorem~\ref{thm:continuum}(c)]
Let $(\psi, \gamma)$ be an equilibrium with the prices $P = e^{-\psi}$, and let the unit cost $F(z) = \inf_{q \in \operatorname{supp} \nu} P(q) \langle z, q \rangle$ be defined for all $z \in L^\infty[0,1]$ with $z \ge \eta/2$, on which it is positive and concave. For $z \in Z_\eta$, the function $s \mapsto F(z + s h_n)$ is concave for $|s| < \eta / (2 \|h_n\|_\infty)$, so that on each line $\{ z + s h_n : s \in \R \}$, the consumers in $Z_\eta$ at which it is not differentiable form a countable set. Since the conditional distributions of $\mu$ on these lines have densities, the set $N_n$ of consumers $z$ for which $s \mapsto F(z + s h_n)$ is not differentiable at $s = 0$ has mass zero.

Let $z$ be a consumer outside $N_1 \cup N_2 \cup \cdots$ with best products $q$ and $q'$. The affine functions $s \mapsto P(q) \langle z + s h_n, q \rangle$ and $s \mapsto P(q') \langle z + s h_n, q' \rangle$ are at least $F(z + s h_n)$ and equal to it at $s = 0$, so that their slopes are both equal to the derivative of $s \mapsto F(z + s h_n)$ at $s = 0$, that is, $\langle h_n, P(q) q - P(q') q' \rangle = 0$ for every $n$. By hypothesis, $P(q) q - P(q') q'$ is then a constant function, and the constant is zero because $\langle z, P(q) q - P(q') q' \rangle = F(z) - F(z) = 0$ and $\int_0^1 z(i)\, di = 1$. Integrating $P(q) q = P(q') q'$ over $[0,1]$ yields $P(q) = P(q')$, and hence $q = q'$. Almost every consumer thus has at most one best product, and since $\gamma$-almost every pair $(z, q)$ consists of a consumer and one of her best products, $\gamma$ is concentrated on the graph of a transport map $T$ with $T_{\#} \mu = \nu$, the quantile function of $\nu$ relative to $\mu$. The map $T$ is Borel on a set of consumers of mass one, because $\gamma$, a Borel measure on a complete separable metric space, is concentrated on a countable union of compact sets of such pairs, and on the projection of each of these sets, $T$ has a compact graph and is therefore continuous.

For a second equilibrium, the unit costs are upper semicontinuous in the weak* topology, as infima of continuous functions, so that $r$ is a Borel function, and the second paragraph of the proof of part (b), which uses neither the compactness of $\operatorname{supp} \nu$ nor the convexity of $\operatorname{supp} \mu$, shows that $T(z)$ is a best product for $z$ at the prices of the second equilibrium for $\mu$-almost every $z$. Since almost every consumer has at most one best product at these prices as well, the two transport maps agree up to a set of consumers of mass zero.
\end{proof}

The example of Section~\ref{sec:continuum} satisfies the hypotheses of Theorem~\ref{thm:continuum}(b) and~(c) on the population. The map $t \mapsto \mathbf 1 + \sum_n t_n h_n$ from the product $\prod_n [-a_n, a_n]$, with the product topology, to $L^\infty[0,1]$ is affine and continuous, because $\| \sum_{n > N} t_n h_n \|_\infty \le \sum_{n > N} a_n \|h_n\|_\infty$ tends to zero as $N \to \infty$. The distribution of $(\xi_1, \xi_2, \dots)$ charges every nonempty open subset of this compact product, so that, by continuity and compactness, the support of $\mu$ is the image of the product, a convex and compact set. The Haar functions are orthogonal in $L^2[0,1]$, so that $t_n = \langle z - \mathbf 1, h_n \rangle / \|h_n\|_2^2$ for $z = \mathbf 1 + \sum_m t_m h_m$; on the line through $z$ parallel to $h_n$, only $t_n$ varies, and by independence its conditional distribution is that of $\xi_n$. If $\langle h_n, y \rangle = 0$ for every $n$, then $\int_I y(i)\, di = |I| \int_0^1 y(i)\, di$ for every dyadic interval $I$, because the indicator function of $I$ is a linear combination of $\mathbf 1$ and of finitely many functions $h_n$, and $y$ is constant by the Lebesgue differentiation theorem.

Proposition~\ref{prop:identification}(a) uses Lemma~\ref{lem:connected}, an extension of Proposition~\ref{prop:uniqueness}.

\begin{lemma}\label{lem:connected}
Let the support of $\mu$ be the closure of a connected open set $U \subset \Delta^{d-1}$. Then the conclusions of Proposition~\ref{prop:uniqueness} hold, with $F_2 = k F_1$ on the positive multiples of the points of $\operatorname{supp} \mu$.
\end{lemma}

\begin{proof}
The first part of the proof of Proposition~\ref{prop:uniqueness} does not use the hypothesis on $\mu$: the set $A$ of consumers $z$ for whom $T_1(z)$ is a best product at both price systems has mass one, so that $P_2(T_1(z)) = r(z) P_1(T_1(z))$ for $z \in A$, with $r = F_2 / F_1$. Every point of $U$ belongs to the support of $\mu$, so that every nonempty open subset of $U$ has positive mass and contains points of $A$. The positive multiples of the points of $A \cap U$ are therefore dense in the open cone $C_U = \{ t x : t > 0,\ x \in U \}$, which is connected because $U$ is. The second part of the proof of Proposition~\ref{prop:uniqueness}, with $C_U$ in the place of $\R^d_{>0}$, shows that $\log r$ is locally Lipschitz with gradient zero almost everywhere on $C_U$, so that $r$ is constant on $C_U$, $r = k$. Since $F_1$ and $F_2$ are continuous on $\R^d_{>0}$, $r = k$ on the positive multiples of the closure of $U$ in $\Delta^{d-1}$, which is the support of $\mu$. Hence $P_2(T_1(z)) = k P_1(T_1(z))$ for $z \in A$, and since $(T_1)_{\#} \mu = \nu$, the prices of $\nu$-almost every product differ by the factor $k$.
\end{proof}

Section~\ref{sec:market} uses Lemma~\ref{lem:wealth}.

\begin{lemma}\label{lem:wealth}
Let $d \ge 2$, and let $\Lambda : \R^d \to \R^d$ be a homeomorphism that maps each budget set $\{ x : \langle p, x \rangle \le w \}$, with $p \in \R^d_{>0}$ and $w \in \R$, onto a budget set at the same prices. Then there are $t > 0$ and $v \in \R^d$ with $\Lambda(x) = tx + v$ for every $x \in \R^d$.
\end{lemma}

\begin{proof}
For $p \in \R^d_{>0}$, let $W_p(w)$ be the wealth of the image of the budget set of wealth $w$. Since $\Lambda$ is injective and preserves inclusions, $W_p : \R \to \R$ is strictly increasing. A homeomorphism maps the boundary of a set onto the boundary of its image, so $\Lambda$ maps the hyperplane $\{ \langle p, x \rangle = w \}$ onto $\{ \langle p, x \rangle = W_p(w) \}$, that is, $\langle p, \Lambda(x) \rangle = W_p(\langle p, x \rangle)$ for every $x$. For linearly independent $p, q \in \R^d_{>0}$, the map $x \mapsto (\langle p, x \rangle, \langle q, x \rangle)$ is onto $\R^2$, and $\langle p + q, \Lambda(x) \rangle = \langle p, \Lambda(x) \rangle + \langle q, \Lambda(x) \rangle$ yields $W_{p+q}(a + b) = W_p(a) + W_q(b)$ for all $a, b \in \R$. Setting $b = 0$ and then $a = 0$ shows that $s \mapsto W_{p+q}(s) - W_{p+q}(0)$ is additive. Being increasing, it is $s \mapsto ts$ for some $t > 0$, and then $W_p(a) = ta + W_p(0)$ and $W_q(b) = tb + W_q(0)$. If $p$ and $q$ are linearly dependent, both have the slope of a third vector of $\R^d_{>0}$ that is independent of them, so $t$ does not depend on $p$. Hence $\langle p, \Lambda(x) - tx \rangle = W_p(0)$ for every $x$ and every $p \in \R^d_{>0}$, and since $\R^d_{>0}$ spans $\R^d$, $\Lambda(x) - tx$ is a constant vector $v$.
\end{proof}

\end{appendices}